\documentclass[journal=tches,version=preprint]{iacrj}
\floatstyle{ruled}\newfloat{algorithm}{tbp}{loa}\floatname{algorithm}{Algorithm}
\usepackage{booktabs,tabularx,pgfplots,placeins}
\pgfplotsset{compat=1.18}
\pdftrailerid{}
\newcommand{\Trials}{6,400}
\newcommand{\Completed}{6,319}
\newcommand{\Related}{719}

\newcommand{\Reads}{6}
\newcommand{\Configurations}{25}
\newcommand{\HostCases}{400}
\newcommand{\GuestCalls}{88}

\newcommand{\WDSpeedOver}{21.71\%}
\newcommand{\WDSizeOver}{20.52\%}
\newcommand{\WDArmSpeedOver}{22.18\%}
\newcommand{\WDArmSizeOver}{20.44\%}

\newcommand{\WDFThreeExact}{659,762}
\newcommand{\WDFOneSDC}{0}
\newcommand{\WDFOneN}{1,400}
\newcommand{\WDFOneMWOne}{22}
\newcommand{\WDFOneMWFive}{19}
\newcommand{\WDFOneMWSixD}{0}
\newcommand{\WDFTwoPairs}{1,108}
\newcommand{\WDTracePairs}{8}
\newcommand{\WDFThreeITSites}{16}
\newcommand{\WDFThreeCovRVInvOtwo}{1.7658}
\newcommand{\WDFThreeCovMThreeInvOtwo}{2.9741}

\newcommand{\WDFThreeCovRVInvOs}{0.0546}
\newcommand{\WDFThreeCovMThreeInvOs}{0.2936}

\newcommand{\WDFOneWorkloads}{22}
\newcommand{\WDFOneRegisterWorkloads}{11}
\newcommand{\WDFOneStackWorkloads}{11}
\newcommand{\WDFOneSDCUpper}{0.27\%}
\newcommand{\WDFOneHaltedBWOne}{173}
\newcommand{\WDFOneHaltedBWSixD}{2}
\newcommand{\WDPreCallKFlips}{57}
\newcommand{\WDPreCallKFlipsWOne}{15}
\newcommand{\WDPreCallKFlipsWFive}{24}
\newcommand{\WDPreCallKFlipsWSixD}{18}
\newcommand{\SpaceChangedSeed}{18}
\newcommand{\SpaceBufSDCWOne}{189}
\newcommand{\SpaceBufSDCWFive}{2}
\newcommand{\SpaceBufSDCWSixD}{184}
\newcommand{\SpaceBufN}{600}
\newcommand{\WDMBUPairsCrossWrapper}{18}
\newcommand{\WDMBUPairsWithinConfig}{8}

\newcommand{\WEFullProofs}{5}
\newcommand{\WEStackLiteralRuns}{40}
\newcommand{\WEStackRuns}{40}

\newcommand{\WEProofCoefficients}{768}
\newcommand{\WERVOtwoCheckedOver}{9.53\%}

\newcommand{\WERVOtwoSixEOver}{22.57\%}

\newcommand{\WERVOsCheckedOver}{9.62\%}

\newcommand{\WERVOsSixEOver}{22.02\%}

\newcommand{\WEMThreeOtwoCheckedOver}{10.06\%}

\newcommand{\WEMThreeOtwoSixEOver}{23.38\%}

\newcommand{\WEMThreeOsCheckedOver}{9.69\%}

\newcommand{\WEMThreeOsSixEOver}{22.07\%}

\newcommand{\WPCheckedTrials}{526,901}
\newcommand{\WPCheckedLeakyN}{262,195}
\newcommand{\WPCheckedLeakyExposed}{154}
\newcommand{\WPCheckedInvN}{262,290}
\newcommand{\WPCheckedInvExposed}{10}
\newcommand{\WPCheckedSitesMin}{2}
\newcommand{\WPCheckedSitesMax}{4}
\newcommand{\WPHardenedTrials}{531,277}
\newcommand{\WPHardenedLeakyN}{264,383}
\newcommand{\WPHardenedInvN}{264,478}
\newcommand{\WPHardenedExposed}{0}
\newcommand{\WPSampleUpper}{0.32\%}
\newcommand{\WPControlTrials}{50,656}
\newcommand{\WPHardDeltaMin}{0.04}
\newcommand{\WPHardDeltaMax}{0.07}
\newcommand{\WPHardPeakDelta}{16}
\newcommand{\WPRebuildIdentical}{3}
\newcommand{\WPRebuildTotal}{4}
\newcommand{\WPReplayTrials}{163}
\newcommand{\WPInspectCount}{2}
\newcommand{\WPInspectWrites}{3,008}
\newcommand{\WPFrameRV}{2,976}
\newcommand{\WPTextRVSpeed}{35,220}
\newcommand{\WPTextRVSize}{23,724}
\newcommand{\WPFrameArm}{2,952}
\newcommand{\WPTextArmSpeed}{26,540}
\newcommand{\WPTextArmSize}{18,632}
\newcommand{\WPFirstRouteSites}{2}
\newcommand{\WPOtherRouteSites}{1}
\newcommand{\WPCheckedExhaustive}{524,485}
\newcommand{\WPHardenedExhaustive}{528,861}
\newcommand{\WPSampleTrials}{2,399}
\newcommand{\WPITSites}{17}
\newcommand{\WPHardMaxRun}{31}
\newcommand{\WPHardMaxRunNonzero}{2}
\newcommand{\WPHardNoCandidate}{20}
\newcommand{\WPHardLength}{4}
\newcommand{\WPHardHalted}{7,082}
\newcommand{\WPCheckedSuccess}{8}
\newcommand{\WPCheckedLength}{4}
\newcommand{\WPCheckedHalted}{6,787}
\newcommand{\WPHardInstrMin}{2,893}
\newcommand{\WPHardInstrMax}{5,369}
\newcommand{\WPCleanVerified}{176}
\newcommand{\WPCleanPerBuild}{44}

\title[running={Fault Limits of Key-Bound Masked Publication}]{Fault Limits of Key-Bound Masked Publication for ML-DSA-44: Cross-ISA Counterexamples, Key Recovery, and a Hardened Release Decision}
\addauthor[inst=1,email=research@securagen.ai]{Georgios Feretzakis}
\addauthor[inst=1]{Alexandros Papaspyridis}
\addaffiliation[city={Athens},country={Greece}]{securagen.ai}
\documentdate{2026-12-04}
\newcommand{\slabelprefix}{}
\begin{document}
\maketitle
\addkeywords{ML-DSA, fault injection, output masking, key recovery, RISC-V, Cortex-M3}
\begin{abstract}
ML-DSA-44 signatures can reach an observable output buffer before local verification rejects the candidate; publicly valid mask faults can disclose secret coefficients. We evaluate direct-buffer sign-then-verify (W1), private staging (W5), and key-bound masked publication (W6d/W6e) on RV32IMC and Cortex-M3 binaries under emulation. Relative to W1, W6d adds \WDSpeedOver{}/\WDSizeOver{} guest instructions on RV32IMC and \WDArmSpeedOver{}/\WDArmSizeOver{} on Cortex-M3 at \texttt{-O2}/\texttt{-Os}. In 1,400 RV signing-core upsets per wrapper, W1/W5/W6d release \WDFOneMWOne{}/\WDFOneMWFive{}/\WDFOneMWSixD{} mask-inconsistent signatures; W6d has \WDFOneSDC{} silent corruptions. Predictable-seed hedged faults yield full single-signature $s_1$ recovery in 800/800 W1/W5 trials and 0/400 W6d trials. Extended RV upsets expose one W6d mask-inconsistent adjacent-bit output in 2,800 trials, 185/8,400 persistent-data silent corruptions, and 18/1,400 pre-call changed-seed alternatives; none of these demonstrates key recovery. Across \WDFThreeExact{} exact W6d post-sign fault occurrences, including pattern retests, we observed no complete candidate; these executions include repeated positions and cover selected post-sign populations. Single targeted packing skips decode all 2,420 candidate bytes on four images. When that candidate is a publicly valid leaky signature caused by an earlier signing-core mask fault, so the skip is a second event, and a clean signature with the same coins is available, the decoded bytes yield 768 of 1,024 $s_1$ coefficients. A three-build, frozen-detector W6e attempt retains five single-skip full-candidate disclosures, verified by the authors from recorded write logs, through SHAKE XOR self-cancellation (\WEProofCoefficients{}/1,024 $s_1$ coefficients each under the same preconditions), plus two RV \texttt{-O2} calls that reported corrupted lengths exceeding the buffer size; its packing sweeps stopped at recorded prefixes. Across four binaries and two fixed faulty candidates, no tested fault in the inspected data-check code caused candidate release, whereas one additional fault in the subsequent release decision exposed the complete candidate in \WPCheckedLeakyExposed{} trials with the valid mask-inconsistent signature and \WPCheckedInvExposed{} with the invalid signature (\WPCheckedExhaustive{} enumerated trials and a \WPSampleTrials{}-trial library sample). A hardened release decision with two independent comparisons and doubly masked publication shows no candidate release, no matching written run containing 16 or more non-zero candidate bytes and no success status in \WPHardenedExhaustive{} exhaustive trials of one additional fault on both ISAs, at \WPHardDeltaMin{}--\WPHardDeltaMax{} percentage points of extra cost; buffer changes, corrupted lengths and halts still occurred. With either release decision, the mask-checked staging wrote no rejected candidate to the output buffer under 3,600 RV32IMC faults per design during or before signing, and our solvers recovered no key coefficients from its releases. Machine-checked Lean~4 statements cover the key binding, the token and mask arithmetic, and a hand-transcribed model of the hardened release decision. No physical fault or side-channel testing was performed.
\end{abstract}

\section{Introduction}
Embedded signing routines usually take a caller-supplied output buffer $B$ and length $L$, and on a microcontroller that buffer may be shared with a radio, DMA engine or another core. The CPU writes signature bytes to $B$, stores $L$ and returns a status code. A normal synchronous caller waits for the return status before reading $B$, while a peripheral with bus access to $B$ can read bytes as soon as they are written. Holding back the store to $L$ does not stop that read, so the point at which the bytes in $B$ become intelligible is part of the API contract.

Verify-after-sign (VAS) has a second boundary that is cryptographic rather than architectural. Public ML-DSA verification checks only that a signature satisfies the public equation for the key, message and context~\cite{fips204}, because the verifier does not hold the secret seed, signing coins or accepting loop counter needed to recompute the signing mask $y$. A faulted signature can pass public verification and still fail a signer-side mask check; this distinction matters even in deterministic signing, where we can compute the exact clean signature for comparison.

This paper makes four contributions. First, we specify an observable-buffer contract for signature output and build a key-bound masked publication wrapper that avoids a full 2,420-byte private staging copy. The unmasking key depends on both the observed inspection evidence and the challenge rebuilt by the verifier, so when either one disagrees, skipping only the final comparison cannot recover the candidate (assuming distinct KDF outputs and distinct stream expansions). Second, we measure on compiled binaries the fault classes that public VAS lets through: partial nonce reuse from a fault produces publicly valid signatures that leak coefficients of $s_1$ against a clean same-coins signature~\cite{bruinderink2018}, and a predictable mask seed leaks $s_1$ from a single hedged signature~\cite{JPD24}, after which $s_1$ is enough for a modified signer to sign any message~\cite{bruinderink2018}. Both direct VAS and plain private staging release these signatures. W6d stopped them in our original sampled signing-core and targeted mask-fault runs, while the extended runs turned up common-mode alternatives and the masked-packing diagnostic exposed the full candidate from one skip. Third, we trace compiler-level hardening from W6 to W6d and then exhibit masked-packing counterexamples in the sealed final binary, reporting both the measured cost and the exact boundary of each tested population. The mechanism is detect-and-scramble with error status and key confirmation; it does not claim classical branchless infective security. Fourth, given a faulty candidate, an exhaustive sweep of one additional fault in private staging with a dual-channel mask check shows that no tested fault in the inspected data-check code caused candidate release, while the single comparison that consumes its result is a single point of failure; a hardened release decision, with two independent comparisons and publication masked by two separately derived masks, removes every observed release in its declared populations at \WPHardDeltaMin{}--\WPHardDeltaMax{} percentage points of cost. Under the faults during and before signing, both checked designs wrote no rejected candidate to $B$ and our solvers recovered no key coefficients from their releases; a Lean~4 model of the hardened decision (Section~\ref{supp:sec:lean}), transcribed by hand from its C code, shows that the only modelled single fault that publishes the candidate overwrites the shared evidence record with its expected value. We observed \WPHardNoCandidate{} trials with non-candidate buffer writes, \WPHardLength{} corrupted lengths and \WPHardHalted{} halts. Across all designs, each exposing fault removes a value or decision computed once on which publication depends. The Lean 4 formalization is publicly available on GitHub (https://github.com/securagenai/mldsa44-fault-limits-lean/tree/v3.6.0) and archived on Zenodo (https://doi.org/10.5281/zenodo.24782398). Section S6 documents which records were retained for each campaign.

Section~\ref{sec:setting} states the setting and prior work. Sections~\ref{sec:contracts} and~\ref{sec:mechanism} define the publication contracts and the W6d mechanism. Section~\ref{sec:clean} reports clean cost, Section~\ref{sec:w6d-fault} evaluates the original fault populations, Section~\ref{sec:space-packing} presents extended upsets and W6d packing counterexamples, Section~\ref{sec:w6e-packing} evaluates bounded packing hardening (W6e) and directly measured W5 checked, Section~\ref{sec:hardened} sweeps the release decision of W5 checked and evaluates the hardened wrapper, Section~\ref{sec:o1} applies the faults during and before signing to both checked designs, and Section~\ref{sec:limits} states the limits and design recommendation. The supplementary Sections~S1--\ref{supp:sec:lean} hold the archival reliability tables, the W4b compiler study, the full clean-cost breakdowns, the provenance table and the machine-checked Lean statements, while the main release measurements stay in the body of the paper.

\section{Setting and prior work}\label{sec:setting}
\paragraph{Signature generation.}
ML-DSA hashes the message, context and public-key binding into a message representative and then loops until an attempt passes. In each iteration the signer expands an ephemeral mask $y$, computes the commitment and derives a challenge from the message representative and the encoded high bits; the response is $z=y+cs_1$ in the polynomial ring, and any range or hint failure sends the signer back for another try. When an attempt succeeds, the packed signature holds the challenge seed, the response and the hints. Fresh coins give hedged signing and fixed coins give the standardized deterministic mode~\cite{fips204,ducas2018}, while the output masking we test below draws from its own separate entropy source in both modes.

\paragraph{Observers and assumptions.}
During the call the local verifier reads the in-memory arguments directly, and any external verifier sees only the final returned bytes and public inputs. Our observer models a peripheral or second domain that watches every write to the 2,420 bytes of $B$ and the 4 bytes of $L$ as it happens, with no read access to the secret key, local polynomials, masking keys or private Keccak state. We assume standard C execution with valid, non-overlapping caller objects and stable inputs. Since every store to $B$ is visible immediately, W5 keeps $B$ untouched until the final successful copy and W6 writes only masked bytes until the final XOR; a consumer that needs a complete, atomic record still needs an ownership or synchronization protocol with the CPU.

\paragraph{Related evidence.}
Checking outputs before releasing them is an old defense, studied by Boneh et al.\ and by Yen and Joye~\cite{boneh1997,YJ00}. Work on infective computation, its fault analysis and ineffective-fault oracles is why we call our masked wrapper detect-and-scramble rather than infective~\cite{YKLM01,GST12,BG13,DEK+18}. Prior lattice-signature studies cover deterministic signing, randomness handling and faulted responses~\cite{bindel2016,bruinderink2018,espitau2017,ravi2019,EAB+23,SJB+26,raviSurvey2024}. Groot Bruinderink and Pessl showed that partial nonce reuse from a fault still passes public verification (so VAS misses it) and that the recovered $s_1$ is enough to sign~\cite{bruinderink2018}; our F2a solver uses their differential relation. Meng showed that sign-then-verify and a signer-side check catch different rejection-sampling faults~\cite{Meng26}, and single-fault forgeries against public verification are what led us to feed the verifier's rebuilt challenge into the outgoing KDF~\cite{BDS23}. Kosuge and Xagawa analyze ML-DSA security under fault injection~\cite{KX25}. Here we observe caller-visible bytes throughout publication on compiled targets and compare how the release decision consumes a check result. Streaming signature publication has precedent in embedded post-quantum implementations~\cite{NRW21}. The NXP abort-signature patent describes a related single-iteration check; our claimed contribution is the combined observable-buffer contract and measured cross-ISA binary hardening, not priority over that check~\cite{RAB+24pat}. Architectural measurements depend on their event population~\cite{mukherjee2003,leveugle2009}. On-orbit observations in satellite RAM include both single- and multiple-bit upsets~\cite{BentoutouD08}. We model the architectural effect of an upset by changing signer state in emulation. No radiation exposure or physical memory layout was measured.

\paragraph{Signing randomness and the release boundary.}
Poddebniak et al. study deterministic signature schemes, and Ravi et al. examine determinism in embedded lattice implementations~\cite{poddebniak2018,raviAsia2019}. Hedging changes the relationship between repeated signatures. Aranha et al. analyze hedged Fiat--Shamir under faults~\cite{aranha2020}; Jendral, Preu\ss{} Mattsson, and Dubrova motivate our predictable-seed hedged test~\cite{JPD24}, and Kelassery Valsaraj et al.\ corrupt the randomness handling of ML-DSA with laser faults on an STM32H7 to forge signatures~\cite{KRBW25}. The correction studies of Islam et al. and Krahmer et al. concern Dilithium, including randomized settings~\cite{islam2022,krahmer2024}. These works motivate keeping signing coins distinct from the independent entropy used to conceal the destination. Even a hedged signer can write an intelligible candidate to caller memory before a verifier has accepted it.

Ulitzsch et al. studied ways to defeat loop-abort countermeasures in lattice signatures~\cite{ulitzsch2023}; W6 checks the response equation at the saved accepting counter, so a clean pass through that check proves neither loop integrity under faults nor a bypass rate. Gen\^{e}t examined fault protection for SPHINCS+~\cite{genet2023}, and binary fault simulators such as ARMORY and ARCHIE show how the chosen simulator and fault-site model define what a campaign actually measures~\cite{armory,archie}. Our instruction counter and write hook trace ordinary execution directly, with denominators counted in calls and stores.

\section{Publication contracts and compiler controls}\label{sec:contracts}
This design began with an observation from our archived deterministic-signing runs (Section~S1 of the supplement): one faulted signature passed OpenSSL verification even though only three of its four row equations matched the clean reference, which showed that public validity alone does not confirm agreement with the signer's internal relations.
Figure~\ref{fig:visibility} outlines when bytes in $B$ become readable under each wrapper, and Table~\ref{tab:properties} lists their main properties and costs.
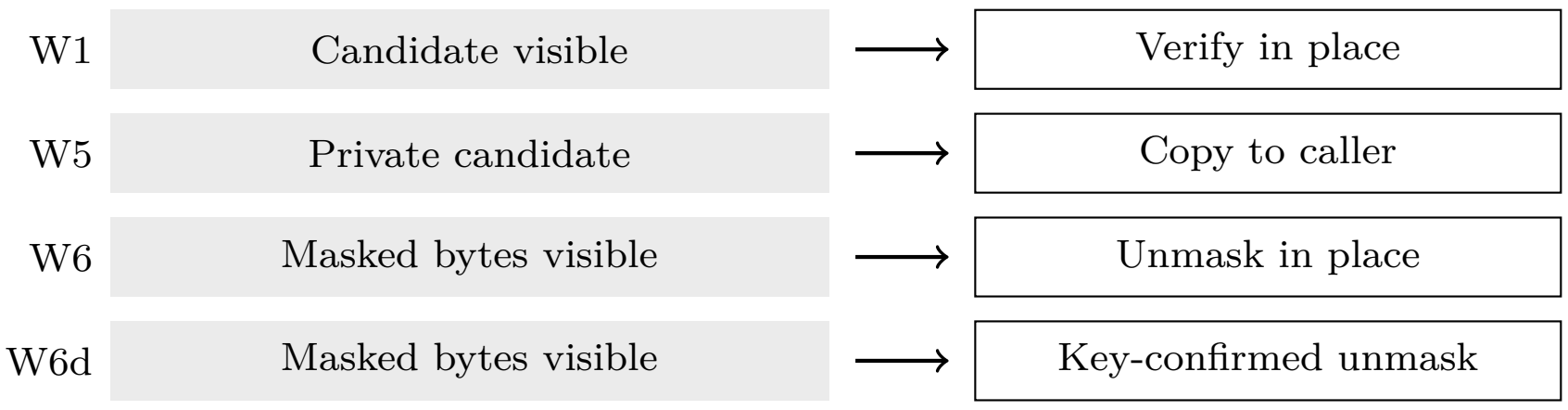
\begin{figure}[htbp]
\centering
\begin{tikzpicture}[x=0.95cm,y=0.74cm,font=\footnotesize]
\foreach \name/\y in {W1/3,W5/2,W6/1,W6d/0}{\node[anchor=east] at (0,\y) {\name};}
\foreach \y/\left/\right in {3/Candidate visible/Verify in place,2/Private candidate/Copy to caller,1/Masked bytes visible/Unmask in place,0/Masked bytes visible/Key-confirmed unmask}{
 \fill[black!8] (0,\y-.38) rectangle (5.4,\y+.38);
 \node at (2.7,\y) {\left};
 \draw[->,thick] (5.6,\y)--(6.3,\y);
 \draw (6.5,\y-.38) rectangle (10.9,\y+.38);
 \node at (8.7,\y) {\right};}
\end{tikzpicture}
\caption{What an observer of $B$ can read during a successful call. Private staging leaves $B$ untouched until the final copy, while W6 and W6d write masked bytes first and unmask in place (W6d only after its evidence and key-confirmation checks, using a key derived from the observed evidence). Box widths are not proportional to execution time.}\label{\slabelprefix fig:visibility}
\end{figure}

\begin{table}[htbp]
\centering\small
\caption{Publication contracts and their principal costs in ordinary execution. All wrappers perform public verification; W6d is the final post-sign-hardened W6 baseline evaluated in Sections~\ref{\slabelprefix sec:clean}--\ref{\slabelprefix sec:space-packing}; Section~\ref{\slabelprefix sec:w6e-packing} evaluates W6e and W5 checked, and Section~\ref{\slabelprefix sec:hardened} W5 hardened.}\label{\slabelprefix tab:properties}
\begin{tabularx}{\linewidth}{l>{\raggedright\arraybackslash}X>{\raggedright\arraybackslash}X>{\raggedright\arraybackslash}X}
\toprule
Entry & Caller sees before release & Additional check or binding & Principal resource cost \\
\midrule
W1 & Candidate bytes & Direct VAS & Baseline \\
W4b & Candidate bytes & Descriptor and length checks & Metadata reads \\
W5 & Unchanged destination & Verify private candidate & Full staging array \\
W6 & Stream-masked bytes & Mask consistency and verifier-bound release & Row checks and stream passes \\
W6d & Stream-masked bytes & Two-channel mask consistency, verifier-bound release, key confirmation and guarded length & Row checks, stream passes and key confirmation \\
\bottomrule
\end{tabularx}
\end{table}

W1 passes $B$ straight into the signer and verifies the output in place, so whenever local verification rejects a candidate, the full plaintext candidate is already sitting in $B$. W4b adds a descriptor to keep verification metadata across the signing call, but it still writes into $B$ directly (the W4b compiler study is in Section~S2).

W5 stages the signature in a private local array, checks the length, verifies the staged bytes and copies them to $B$ only after verification succeeds, setting $L$ last. When the caller buffers are disjoint, an ordinary failure leaves $B$ and $L$ untouched at the cost of a full 2,420-byte staging array. In the archived host IR check, signing, verification and the release copy all point to that same local array, and the clean guest traces independently record the writes to $B$ on success.

W6 trades away the untouched-buffer rule to avoid the staging array: it writes stream-masked bytes into $B$ before verification runs. On an error, $B$ has already been modified and any earlier value of $L$ can be stale, so a caller must still check the return status before using $B$. The goal is that a reader without the fresh masking key cannot decode the candidate from $B$ before release (a reader with access to private RAM is out of scope). Our initial post-sign W6d sweeps looked for complete-candidate exposure in selected wrapper-control and row-check sites, while the targeted packing diagnostic of Section~\ref{sec:space-packing} later found full public-stream decoding and raw-byte spans from single skips.

\section{Masked packing and challenge-bound release}\label{sec:mechanism}
Algorithm~\ref{alg:release} sets out the final W6d flow from signing acceptance through publication, where the two challenge inputs come from separate computations.

\begin{algorithm}[tb]
\caption{Final \texttt{W6d\_release} publication on a valid API call.}
\label{alg:release}
\small\raggedright
\textbf{Inputs} $B,L,sk,pk,m,$ context, signing coins.\quad
\textbf{Output} Status; assign $L$ only after successful release.\\
$F(b,E,\widetilde c)=\mathrm{SHAKE256}(\texttt{MLDSA44\_RELEASE}\parallel b\parallel E\parallel\widetilde c,32)$; $S(k)$ is the 2,420-byte \texttt{MLDSA44\_STREAM} expansion.\\
$H(x)=\mathrm{SHAKE256}(x,32)$. $E_*=\mathrm{LE64}(V_*)\parallel\mathrm{LE64}(N_*)\parallel\mathrm{LE64}(M_*)\parallel 0^{256}$, where the fixed verification, norm and mask constants $V_*,N_*,M_*$ each equal the XOR of their four row step words.
\begin{enumerate}\setlength{\itemsep}{1pt}
\item Draw a fresh 32-byte secret $b$ and run signing to acceptance, keeping $\kappa^*$, $\widetilde c_{\rm sig}$, the response rows and the hints; if signing fails, wipe local state and return an error.
\item Compute $k_{\rm in}=F(b,E_*,\widetilde c_{\rm sig})$ and save the tag $K_{\rm in}=H(\texttt{MLDSA44\_KCONF}\parallel k_{\rm in})$. Pack each standardized wire chunk and XOR it with $S(k_{\rm in})$ before its first write to $B$.
\item Read the masked bytes from $B$ and independently recompute $\mu$, $\rho^{\prime\prime}$ and $\widetilde c_{\rm ver}$. Compare the decoded $\widetilde c_{\rm in}$ against $\widetilde c_{\rm ver}$ in constant time and clear the verification word if they differ. For each row, set two memory-backed failure words to $2^{32}-1$ and compare $\operatorname{canon}(z-cs_1)$ against $\operatorname{canon}(y')$ in separate forward and reverse 256-coefficient loops that check both the loop count and pointer disjointness. Route the forward word only to mask token $M$ and the reverse word only to the digest residual, then wipe the row and decoded scratch buffers.
\item Build $E_{\rm obs}$ from the verification, norm, mask and digest words, then compute $k_{\rm out}=F(b,E_{\rm obs},\widetilde c_{\rm ver})$ and $K_{\rm out}=H(\texttt{MLDSA44\_KCONF}\parallel k_{\rm out})$.
\item Check $E_{\rm obs}=E_*$ and $K_{\rm out}=K_{\rm in}$ in constant time and write their combined failure word to memory. On mismatch, wipe all keys and return an error with $B$ left scrambled; on match, XOR $S(k_{\rm out})$ into $B$ in place and wipe the stream state.
\item Confirm that both stored copies of the $L$ pointer agree, then call a separate publication helper that checks the release status and the memory-backed failure word before setting $L=2420$ and returning~0. Wipe the remaining wrapper state, challenge, evidence and prefixes.
\end{enumerate}
\end{algorithm}

\paragraph{Storage schedule.}
We keep the portable signer's rejection loop unchanged, reuse consumed mask-polynomial storage to hold the accepted response rows and save the accepting counter only once every signing check passes. Hints are encoded privately, and each response row is packed in turn while a SHAKE256 stream masks every chunk before its first write to $B$. Rejected attempts never touch $B$ and no full private wire buffer is allocated. During inspection, the verifier reads the masked bytes sequentially, keeps transformed response rows for the matrix product and rebuilds the public challenge from the reconstructed high bits.

\paragraph{Key transcripts.}
Write $b$ for the fresh 32-byte base secret and $E_*$ for the expected evidence string. That 56-byte record holds three 64-bit little-endian stage words (verification, norm and mask) followed by a 32-byte zero digest, with each accepted row XORing a distinct step word into its stage word. The three stage constants have Hamming weight 32, the twelve step words have weights from 28 to 36 and any two of these 15 values differ in at least 21 bits; these are properties of the chosen encoding and do not give an empirical failure probability. Taking $H$ to be SHAKE256 truncated to 32 bytes and $D=\texttt{MLDSA44\_RELEASE}$, Algorithm~\ref{alg:release} uses $F(b,E,c)=H(D\parallel b\parallel E\parallel c)$ to compute
\[
 k_{\rm in}=H(D\parallel b\parallel E_*\parallel\widetilde c_{\rm sig}),\qquad
 k_{\rm out}=H(D\parallel b\parallel E_{\rm obs}\parallel\widetilde c_{\rm ver}).
\]
Whenever $E_{\rm obs}\neq E_*$ or $\widetilde c_{\rm ver}\neq\widetilde c_{\rm sig}$, the two KDF preimages differ, so assuming distinct KDF outputs we get $k_{\rm out}\neq k_{\rm in}$; if distinct keys also expand to distinct streams, skipping only the final comparison XORs a wrong stream into $B$ and does not recover the candidate. When both match, the keys agree and the in-place XOR uncovers the valid signature. Stream expansion uses the domain label \texttt{MLDSA44\_STREAM}. On the host we draw $b$ from \texttt{getrandom}, while the embedded harness reads a one-use entropy mailbox; any real deployment has to supply fresh secret entropy, which repeated deterministic calls test directly.

\paragraph{Internal consistency.}
At the saved accepting counter $\kappa^*$, the checker independently rebuilds the message representative and mask seed from the signing inputs. For each response row $j$, it expands $y'_j$ with little-endian nonce $\kappa^*+j$, unpacks secret-key row $j$, computes the challenge product and compares
\[
 \operatorname{canon}(y'_j)
 \quad\text{and}\quad
 \operatorname{canon}(z_j-cs_{1,j})
\]
for every coefficient modulo $q$. W6d runs the cheap subtraction and canonical reduction twice in separate forward and reverse 256-coefficient passes that feed two fail-closed words in memory: the forward word controls the row mask token, the reverse word feeds the evidence digest and both passes verify their iteration count and pointer disjointness. Keeping the expensive NTT product and mask expansion shared is where most of the instruction saving over the dual-recompute build comes from (Section~\ref{sec:clean}). Differences combine by bitwise OR so mismatches cannot cancel, though this only provides an equality test under our single-site fault model and does not rule out arbitrary common-mode faults.

In the compiled RV32 binary we duplicate the \texttt{s6} spill and reload around \texttt{mask\_row}, clear \texttt{s5} before inspection and clear \texttt{a4}/\texttt{a5} before calling release; on Thumb-2 we clear \texttt{r4}--\texttt{r11} around inspection and \texttt{r3} before release. Together with the duplicated RV \texttt{sw/lw s6} pair, these register barriers make a skipped scratch-pointer move fault at address zero instead of picking up the caller's $L$ pointer under the tested GCC~13.2 register allocation, and we verify their presence on the sealed binaries. Keeping two volatile copies of the $L$ pointer and comparing them before release and again before publication also catches a signing-time upset of one copy before $L$ is written, but it does not cover a fault inside the comparison itself or the other length-corruption paths in Section~\ref{sec:w6e-packing}.

\paragraph{Release.}
After decoding setup finishes, the wrapper wipes $k_{\rm in}$. The verifier checks the decoded challenge $\widetilde c_{\rm in}$ against its rebuilt $\widetilde c_{\rm ver}$ with the pinned constant-time comparison, clears the verification token on mismatch and feeds $\widetilde c_{\rm ver}$ into the outgoing KDF. W6d also saves the confirmation tag $H(\texttt{MLDSA44\_KCONF}\parallel k_{\rm in})$ and checks it against the tag computed from $k_{\rm out}$. The release function checks both the evidence record and the confirmation tag \emph{before} unmasking and stores their combined failure word in memory; a separate publication helper checks both the release status and that memory word before writing $L$. On a clean call the two KDF preimages match and the in-place XOR exposes the signature, while the status check and key binding protect against different faults.

\section{Clean evaluation}\label{sec:clean}
\paragraph{Methods.}
Every wrapper builds against the same pinned portable mldsa-native source~\cite{mldsanative}. We compiled common RV32IMC and Cortex-M3 Thumb-2 images for final W6d with GCC~13.2 at \texttt{-O2} and \texttt{-Os}, and used Unicorn~\cite{QuynhV15} to count guest instructions up to return (so Cortex-M3 figures are emulated instruction counts, not cycle counts). Each paired run uses the same key, message, context and signing coins across wrappers, while key generation, host verification and mailbox entropy run outside the guest count. Peak stack comes from stack painting, which records the deepest modified byte below the entry stack pointer and does not check whether bytes were wiped later. Older W1/W5/W6 timing, phase, memory and trace tables are archived in Sections~S3 and~S4.

\paragraph{Wire compatibility and invariants.}
In the older host suite, all \HostCases{} cases matched byte for byte across W1, W5 and W6 and passed both the pinned verifier and OpenSSL, and the final W6d host suite passed 400 cases separately; both suites vary message and context lengths, including empty ones. Calling W6d twice in deterministic mode gave different masked bytes in $B$ and the exact same final signature. Unit tests also checked mismatched evidence, challenges and confirmation tags to verify that $B$ stayed scrambled and $L$ stayed unchanged; compiled-binary fault injection is left to F3.

\paragraph{Cost and storage.}
Table~\ref{tab:w6d-clean} lists the final RV32 costs and Table~\ref{tab:w6d-arm-clean} gives the emulated Cortex-M3 costs for W6d. At \texttt{-O2}, W6d cuts the static wrapper frame by 78.8\% against W5 (528 against 2,496 bytes), while total peak stack drops by only 4.2\% (50,056 against 52,232 bytes) because the portable signing core dominates the stack. On compact signers that fit under 12~KB for Dilithium3~\cite{GKS21}, removing a signature-sized staging buffer is a much bigger share of RAM; note also that stack painting misses reserved stack slots that are never written. Without the later publication guard, the dual-recompute build (W6c dual in Table~\ref{tab:w6d-clean}) adds 29.12\% on RV32 at \texttt{-O2}, while W6d adds \WDSpeedOver{}. Against the guarded dual variant, W6d saves 930,684 instructions in the mask-consistency phase at \texttt{-O2} because it shares the NTT and mask expansion and repeats only the cheap subtraction and comparison loops; mask consistency is still the single largest phase added over W1.

\paragraph{Visibility and compiled structure.}
In clean runs $B$ receives only masked writes before the unmasking pass, and $L$ is written only after the last signature byte. Our RV32 control-flow check verifies \texttt{inspect} $\to$ \texttt{release} $\to$ \texttt{publish\_length} dominance, verifier-challenge binding in the KDF, XOR-only stores to $B$, the dual guard on the sole store to $L$, fail-closed row checks and the volatile wipe loop; on Cortex-M3 we check the corresponding instruction and call patterns. Histograms of masked buffers can catch gross leaks or ordering bugs but cannot show computational indistinguishability, which rests on fresh secret entropy and SHAKE256, and neither static check replaces the fault sweeps.

\begin{table*}[tb]\centering\scriptsize\setlength{\tabcolsep}{3pt}
\caption{Paired RV32IMC clean cost. Instruction means are over 44 calls per build; percentages are relative to W1. Text is the linked common-image size for each W6-family variant, not an isolated wrapper size; W1 and W5 are linked into every common image. W6c dual is the dual-recompute variant without the later \texttt{publish\_length} guard. Display values are rounded from the exact JSON.}\label{\slabelprefix tab:w6d-clean}
\begin{tabular}{llrrrrr}\toprule
Build & Wrapper & Mean instructions & Overhead (\%) & Static frame (B) & Peak stack (B) & Common .text (B) \\ \midrule
\texttt{-O2} & W1 & 12,469,320.1 & 0.00 & 32 & 49,768 & --- \\
\texttt{-O2} & W5 & 12,481,481.1 & 0.10 & 2,496 & 52,232 & --- \\
\texttt{-O2} & W6 & 15,043,894.8 & 20.65 & 480 & 50,008 & 30,274 \\
\texttt{-O2} & W6b & 15,043,926.8 & 20.65 & 480 & 50,008 & 30,292 \\
\texttt{-O2} & W6c dual & 16,099,862.8 & 29.12 & 528 & 50,056 & 30,898 \\
\texttt{-O2} & W6d & 15,176,602.3 & 21.71 & 528 & 50,056 & 31,070 \\
\texttt{-Os} & W1 & 8,343,931.8 & 0.00 & 32 & 49,524 & --- \\
\texttt{-Os} & W5 & 8,360,931.8 & 0.20 & 2,496 & 51,988 & --- \\
\texttt{-Os} & W6 & 9,903,833.8 & 18.70 & 480 & 49,764 & 20,012 \\
\texttt{-Os} & W6b & 9,903,861.8 & 18.70 & 480 & 49,764 & 20,032 \\
\texttt{-Os} & W6c dual & 10,567,624.8 & 26.65 & 512 & 49,796 & 20,616 \\
\texttt{-Os} & W6d & 10,056,071.8 & 20.52 & 528 & 49,812 & 20,708 \\
\bottomrule\end{tabular}\end{table*}

\begin{table}[tb]\centering\scriptsize\setlength{\tabcolsep}{3pt}
\caption{Emulated Cortex-M3 clean cost over 44 paired calls per build, in guest instructions rather than cycles. Text is the common linked image.}\label{\slabelprefix tab:w6d-arm-clean}
\begin{tabular}{llrrrrr}\toprule
Build & Wrapper & Mean instr. & vs W1 (\%) & Frame (B) & Peak (B) & .text (B) \\ \midrule
\texttt{-O2} & W1 & 8,045,075.9 & 0.00 & 48 & 49,660 & 23,540 \\
\texttt{-O2} & W5 & 8,054,781.9 & 0.12 & 2,472 & 52,084 & 23,540 \\
\texttt{-O2} & W6d & 9,829,263.0 & 22.18 & 560 & 49,932 & 23,540 \\
\texttt{-Os} & W1 & 7,773,833.9 & 0.00 & 48 & 49,528 & 16,644 \\
\texttt{-Os} & W5 & 7,785,962.9 & 0.16 & 2,472 & 51,952 & 16,644 \\
\texttt{-Os} & W6d & 9,362,574.0 & 20.44 & 552 & 49,808 & 16,644 \\
\bottomrule\end{tabular}\end{table}

\section{Unified binary-level fault and recovery evaluation}
\label{sec:w6d-fault}
\paragraph{Method and scope.}
The fault campaigns run on the same audited RV32IMC \texttt{-O2} and \texttt{-Os} binaries carrying W1, W5 and \texttt{W6d\_release}, plus matching common Thumb-2 builds for Cortex-M3. Unicorn~2.1.4 reloads post-sign CPU and RAM snapshots, steps by native guest instruction count and logs every write to $B$ and $L$. We follow the explicit fault-site accounting of ARMORY and ARCHIE~\cite{armory,archie} without estimating physical glitch probabilities. Seeded random arms in F1 and F2 carry 95\% Wilson intervals~\cite{wilson1927}; in F3, exhaustive sweeps report exact counts without binomial bounds, while the random sub-samples (the W6d helper arms in Table~\ref{tab:w6d-f3-control}, with bounds in the artifact, and the Section~\ref{sec:hardened} library samples, with largest upper bound \WPSampleUpper{}) carry 95\% Wilson intervals. The five mask-row patterns retest the same sites with different faulted values and are never pooled as independent trials.

\paragraph{F1: common signing-core upsets.}
On RV32IMC we inject 500 deterministic and 200 hedged single-bit register or active-stack flips per wrapper and build across our existing workloads (Table~\ref{tab:w6d-f1}). Since W1 signs straight into $B$, every rejected W1 call leaves a complete plaintext candidate in $B$ before return (counted under P), while W5 never wrote $B$ on rejection. W6d writes only masked bytes, so its P classifier checks whether the first complete pass over $B$ is publicly valid or equal to the clean reference, which never happened; because the two P criteria differ, W1 and W6d are not directly comparable in that column. W6d had \WDFOneSDC{}/\WDFOneN{} silent corruptions (pooled 95\% Wilson upper bound \WDFOneSDCUpper{}) and no sampled status or length anomalies, while the T column includes \WDFOneHaltedBWOne{} W1 runs and \WDFOneHaltedBWSixD{} W6d runs that wrote to $B$ before halting. We also replayed archived W6b hedged trial~94, where an upset altered the shared incoming key inside Keccak and the call returned success with a scrambled buffer that failed verification; in a sealed replay on W6d, the call returns $-1$ with sentinel $L=99$ and zero recovered $s_1$ coefficients because the outgoing confirmation tag does not match the tag kept at packing (a single targeted replay, not a statistical rate).
\begin{table*}[tb]\centering\scriptsize\setlength{\tabcolsep}{2.5pt}
\caption{F1 uniform signing-core upsets. I: identical; C/M: valid mask-consistent/inconsistent alternative; P: rejected after pre-release exposure of the complete candidate (W6d: first-pass criterion in the text); D: any other rejected call; S: silent data corruption; T: halt or timeout. Wilson 95\% intervals apply only to these randomly sampled trials and do not account for clustering over \WDFOneWorkloads{} workloads.}\label{\slabelprefix tab:w6d-f1}
\begin{tabular}{lllrrrrrrrrr}\toprule
Build & Mode & Wrapper & $N$ & I & C & M & D & P & S & T & S 95\% CI \\ \midrule
\texttt{-O2} & Det. & W1 & 500 & 272 & 18 & 11 & 0 & 99 & 0 & 100 & 0.00--0.76 \\
\texttt{-O2} & Det. & W5 & 500 & 281 & 12 & 6 & 95 & 0 & 0 & 106 & 0.00--0.76 \\
\texttt{-O2} & Det. & W6d & 500 & 285 & 21 & 0 & 92 & 0 & 0 & 102 & 0.00--0.76 \\
\texttt{-O2} & Hed. & W1 & 200 & 107 & 10 & 2 & 0 & 44 & 0 & 37 & 0.00--1.88 \\
\texttt{-O2} & Hed. & W5 & 200 & 108 & 10 & 2 & 35 & 0 & 0 & 45 & 0.00--1.88 \\
\texttt{-O2} & Hed. & W6d & 200 & 122 & 5 & 0 & 38 & 0 & 0 & 35 & 0.00--1.88 \\
\texttt{-Os} & Det. & W1 & 500 & 269 & 9 & 7 & 0 & 105 & 0 & 110 & 0.00--0.76 \\
\texttt{-Os} & Det. & W5 & 500 & 248 & 13 & 8 & 105 & 0 & 0 & 126 & 0.00--0.76 \\
\texttt{-Os} & Det. & W6d & 500 & 273 & 15 & 0 & 106 & 0 & 0 & 106 & 0.00--0.76 \\
\texttt{-Os} & Hed. & W1 & 200 & 97 & 8 & 2 & 0 & 50 & 0 & 43 & 0.00--1.88 \\
\texttt{-Os} & Hed. & W5 & 200 & 103 & 7 & 3 & 48 & 0 & 0 & 39 & 0.00--1.88 \\
\texttt{-Os} & Hed. & W6d & 200 & 116 & 5 & 0 & 39 & 0 & 0 & 40 & 0.00--1.88 \\
\bottomrule\end{tabular}\end{table*}

\paragraph{F2a/F2b: deterministic partial-mask recovery.}
When a clean reference $(\widetilde c,z)$ and a publicly valid partial-mask fault $(\widetilde c',z')$ share the same signing coins, every untouched row obeys $z_j-z'_j=(c-c')s_{1,j}$. Our solver uses FIPS~204 bit-reversal NTT and \textsc{SampleInBall}, inverts the nonzero NTT slots of $c-c'$, accepts a row only if every solved coefficient is in $[-2,2]$ and checks the result against both the public $t_1$ relation and the unpacked test key. Faulting one mask row leaves three intact rows (768 of 1,024 coefficients), and two signatures faulted in distinct rows give all 1,024; since a clean same-coins reference is required, this is not a generic attack on fresh hedged signatures. Table~\ref{tab:w6d-f2} lists the single-fault recoveries alongside the \WDFTwoPairs{} full-recovery pairs. W6d released no publicly valid mask-inconsistent signature in either arm and left $B$ scrambled, while F2b's random register and stack flips inside \textsc{ExpandMask} give a different M rate from targeted F2a row flips.
\begin{table*}[tb]\centering\scriptsize\setlength{\tabcolsep}{3pt}
\caption{F2a single-row mask flips and F2b ExpandMask-window upsets, $N=200$ per row. M counts publicly valid mask-inconsistent releases. One W5 \texttt{-O2} F2b release changed two rows; the same-coins solver recovers 512 coefficients from it. 3R reconstructs 768 coefficients using a clean same-coins reference; pairs reconstruct 1,024 coefficients and are combinatorial, without Wilson intervals. Time is mean three-row solver milliseconds; entropy is the minimum observed residual-buffer bits/byte. The W5 F2b zeros have 33/34 samples and describe an unchanged sentinel buffer, not concealed ciphertext.}\label{\slabelprefix tab:w6d-f2}
\begin{tabular}{lllrrrrrr}\toprule
Build & Arm & Wrapper & M & M 95\% CI & 3R & Full pairs & Time (ms) & Ent. \\ \midrule
\texttt{-O2} & F2a & W1 & 51/200 & 19.96--31.96 & 51 & 224 & 63.4 & --- \\
\texttt{-O2} & F2a & W5 & 58/200 & 23.15--35.64 & 58 & 295 & 92.6 & --- \\
\texttt{-O2} & F2a & W6d & 0/200 & 0.00--1.88 & 0 & 0 & --- & 7.903 \\
\texttt{-O2} & F2b & W1 & 21/200 & 6.97--15.52 & 21 & 39 & 67.0 & --- \\
\texttt{-O2} & F2b & W5 & 19/200 & 6.17--14.36 & 18 & 34 & 100.8 & 0.000 \\
\texttt{-O2} & F2b & W6d & 0/200 & 0.00--1.88 & 0 & 0 & --- & 7.903 \\
\texttt{-Os} & F2a & W1 & 47/200 & 18.16--29.84 & 47 & 193 & 100.5 & --- \\
\texttt{-Os} & F2a & W5 & 51/200 & 19.96--31.96 & 51 & 237 & 91.6 & --- \\
\texttt{-Os} & F2a & W6d & 0/200 & 0.00--1.88 & 0 & 0 & --- & 7.908 \\
\texttt{-Os} & F2b & W1 & 30/200 & 10.71--20.61 & 30 & 71 & 98.2 & --- \\
\texttt{-Os} & F2b & W5 & 14/200 & 4.22--11.41 & 14 & 15 & 90.6 & 0.000 \\
\texttt{-Os} & F2b & W6d & 0/200 & 0.00--1.88 & 0 & 0 & --- & 7.907 \\
\bottomrule\end{tabular}\end{table*}

\paragraph{F2c and F2c-prime: hedged seed faults.}
A single-bit flip in an unknown $\rho^{\prime\prime}$ seed only yields another valid hedged signature under an unknown pseudorandom seed; W1 and W5 release those outputs without exposing the key, while W6d catches them because it recomputes the seed independently. The separate F2c-prime experiment skips the signer's seed-hash call so the retained seed is known zero. Its single-signature solver enumerates $\kappa\in\{0,4,8,\ldots,200\}$, expands the predicted mask and solves $s_1=(z-y)/c$ in the NTT domain, requiring the coefficient bound and public-$t_1$ consistency. Both W1 and W5 release and yield full 1,024-coefficient recovery in 200/200 seeded hedged trials per build (800 successful trial-level recoveries over the two wrappers and builds, not 800 distinct keys); W6d released none (0/200 per build) and left sentinel $L=99$. Every trial applies the same fixed skip and only the seeded inputs vary, so the 95\% Wilson upper limit of 1.88\% per build describes input variation, not a fault probability. These two fault models must not be conflated. The sealed F2c-prime record tests the compiled signer hash-call skip with its destination verified zero before the call; an empty-sponge absorb-skip case has no sealed result.
Table~\ref{tab:w6d-f2c} separates the two hedged seed populations.
\begin{table}[tb]\centering\scriptsize\setlength{\tabcolsep}{3pt}
\caption{Hedged seed faults, $N=200$ per row. Ordinary F2c changes an unknown $\rho^{\prime\prime}$ seed; its valid releases are not key exposure. F2c-prime skips the signer hash call with a known-zero seed buffer: full recovery means all 1,024 $s_1$ coefficients from one released signature. Intervals are Wilson 95\% over the seeded inputs; F2c-prime applies one fixed skip, so its interval is not a fault probability. Entropy is minimum concealed residual bits/byte.}\label{\slabelprefix tab:w6d-f2c}
\begin{tabular}{llrrrrr}\toprule
Build & Wrapper & F2c release & F2c-prime full $s_1$ & 95\% CI & Detected & Ent. \\ \midrule
\texttt{-O2} & W1 & 200/200 & 200/200 & 98.12--100.00 & 0/200 & --- \\
\texttt{-O2} & W5 & 200/200 & 200/200 & 98.12--100.00 & 0/200 & --- \\
\texttt{-O2} & W6d & 0/200 & 0/200 & 0.00--1.88 & 200/200 & 7.900 \\
\texttt{-Os} & W1 & 200/200 & 200/200 & 98.12--100.00 & 0/200 & --- \\
\texttt{-Os} & W5 & 200/200 & 200/200 & 98.12--100.00 & 0/200 & --- \\
\texttt{-Os} & W6d & 0/200 & 0/200 & 0.00--1.88 & 200/200 & 7.900 \\
\bottomrule\end{tabular}\end{table}

\paragraph{F3: counterexample-guided hardening.}
W5 releases the publicly valid leaky S2 candidate even without any wrapper fault. An archived note records a single pointer-aliasing skip in the early W6 images at RV PCs \texttt{0x16232} and \texttt{0x138ba}, though those binaries are not included in the artifact and cannot be replayed from it. W6b's anti-aliasing check removed that wrapper-control bypass, yet direct skips in its real \texttt{mask\_row} produced four full plaintext leaks in four targeted sites per RV build, each permitting 768-coefficient recovery. An intermediate W6c design shared $t=z-cs_1$ preprocessing: the archived \texttt{0x14672} \texttt{sub a4,a4,a3} skip made both later comparison channels agree on one corrupted coefficient (1/24,942 tested sites). That prepatch ELF is not retained, so this instruction attribution rests on the archived annotation. An archived diagnosis of the W6c \texttt{-O2} ELF attributes a separate length anomaly to skipping the saved-register spill \texttt{sw s6,48(sp)} at \texttt{0x145a2}: the skip later routed a public pointer through scratch storage and corrupted $L$ while the call returned an error. That ELF and its per-call diagnosis are not part of this artifact, so this observation cannot be reproduced from it. W6d duplicates the fault-sensitive saved-register preservation, separates the comparison arithmetic while sharing expensive NTT and mask expansion, and guards publication with the release result and a memory-backed key/evidence failure word.

Table~\ref{tab:w6d-f3-control} gives exact RV wrapper-control skips and branch flips, with 300 uniformly sampled helper sites per scenario/build. Table~\ref{tab:w6d-f3-exact} includes every dynamic instruction in five faulted-row patterns, inlined inspect sites, and the Cortex-M3 post-sign sweeps. Across the \WDFThreeExact{} exact trial occurrences in that latter table, there is no observed complete-candidate exposure or completed-call status/length anomaly; this is a conditional result on the declared sites and patterns. On the invalid fixture (Inv), unique RV control and inspection skips cover \WDFThreeCovRVInvOtwo{}\%/\WDFThreeCovRVInvOs{}\% of the post-sign trace (\texttt{-O2}/\texttt{-Os}); the row sweep uses other snapshots. The M3 Inv control/row union covers \WDFThreeCovMThreeInvOtwo{}\%/\WDFThreeCovMThreeInvOs{}\%, excluding \WDFThreeITSites{} unexecuted IT-block occurrences across both fixtures. Retesting patterns and branch flips raises the trial count without adding unique skip positions. On the same Cortex-M3 binaries, plain W5 had both full and partial candidate exposures (per-site counts are in Section~S5 of the supplement), and a halted run still counts as an exposure if the observer saw the candidate before the halt. In five targeted two-fault pairs per RV build, the pair skipping both publication guards left $L=2420$ with a scrambled $B$ (returning~0 at \texttt{-O2} and $-1$ at \texttt{-Os}), so status/length spoofing in that post-sign pair set took two faults; single-skip packing exposures on a faulty candidate and a persistent-data status-integrity failure sit outside that set and are reported in Section~\ref{sec:space-packing}.
\begin{table}[tb]\centering\scriptsize\setlength{\tabcolsep}{3pt}
\caption{Final W6d RV32 post-sign wrapper control. Each cell is tested sites/complete-candidate exposures/completed-call status-or-length anomalies. Control skips and branch flips are exhaustive; each 300-site helper arm is a random sample (Wilson intervals in the artifact).}\label{\slabelprefix tab:w6d-f3-control}
\begin{tabular}{llrrr}\toprule
Build & Case & Control skips & Branch flips & Helper sample \\ \midrule
\texttt{-O2} & S1 & 1,891/0/0 & 127/0/0 & 300/0/0 \\
\texttt{-O2} & S2 & 1,886/0/0 & 127/0/0 & 300/0/0 \\
\texttt{-Os} & S1 & 1,052/0/0 & 39/0/0 & 300/0/0 \\
\texttt{-Os} & S2 & 1,048/0/0 & 39/0/0 & 300/0/0 \\
\bottomrule\end{tabular}\end{table}
\begin{table*}[tb]\centering\scriptsize\setlength{\tabcolsep}{4pt}
\caption{Complete exact single-site sweeps on final W6d. The five RV row patterns retest dynamic sites under different values and are never treated as independent binomial trials; no Wilson intervals are assigned. Called NTT/Keccak library internals are outside these exhaustive populations. The \WDFThreeITSites{} Cortex-M3 sites inside Thumb IT blocks, at which the emulator cannot stop and no fault was injected, are excluded.}\label{\slabelprefix tab:w6d-f3-exact}
\begin{tabular}{lllrrr}\toprule
Population & Build & Pattern/case & Sites & Full candidate & Status/length anomaly \\ \midrule
RV row & \texttt{-O2} & coefficient\_0 & 34,179 & 0 & 0 \\
RV row & \texttt{-O2} & coefficient\_127 & 34,179 & 0 & 0 \\
RV row & \texttt{-O2} & coefficient\_255 & 34,179 & 0 & 0 \\
RV row & \texttt{-O2} & multi\_coefficient & 34,179 & 0 & 0 \\
RV row & \texttt{-O2} & archived\_real\_s2 & 34,179 & 0 & 0 \\
RV row & \texttt{-Os} & coefficient\_0 & 10,096 & 0 & 0 \\
RV row & \texttt{-Os} & coefficient\_127 & 10,096 & 0 & 0 \\
RV row & \texttt{-Os} & coefficient\_255 & 10,096 & 0 & 0 \\
RV row & \texttt{-Os} & multi\_coefficient & 10,096 & 0 & 0 \\
RV row & \texttt{-Os} & archived\_real\_s2 & 10,096 & 0 & 0 \\
RV inspect & \texttt{-O2} & S1\_invalid & 94,332 & 0 & 0 \\
RV inspect & \texttt{-O2} & S2\_valid\_leaky & 94,314 & 0 & 0 \\
RV inspect & \texttt{-Os} & S1\_invalid & 950 & 0 & 0 \\
RV inspect & \texttt{-Os} & S2\_valid\_leaky & 932 & 0 & 0 \\
M3 post-sign & \texttt{-O2} & S1\_invalid & 113,572 & 0 & 0 \\
M3 post-sign & \texttt{-O2} & S2\_valid\_leaky & 113,555 & 0 & 0 \\
M3 post-sign & \texttt{-Os} & S1\_invalid & 10,381 & 0 & 0 \\
M3 post-sign & \texttt{-Os} & S2\_valid\_leaky & 10,351 & 0 & 0 \\
\bottomrule\end{tabular}\end{table*}

Table~\ref{tab:w6d-arm-w5} gives the Cortex-M3 W5 comparison; Figure~\ref{fig:w6d-fault} summarizes the RV results.
\begin{table}[tb]\centering\scriptsize\setlength{\tabcolsep}{3pt}
\caption{Cortex-M3 W5 comparison on the same common ELFs. Complete candidate observation is prioritized even if the CPU later halts. Partial plaintext copies are classified separately. S2 is a publicly valid leaky signature that W5 releases at baseline. Exact tested sites; no Wilson intervals.}\label{\slabelprefix tab:w6d-arm-w5}
\begin{tabular}{llrrrr}\toprule
Build & Case & Sites & Full candidate & Partial candidate & Full before halt \\ \midrule
\texttt{-O2} & S1 & 846 & 1 & 0 & 0 \\
\texttt{-O2} & S2 & 12,964 & 2,607 & 9,679 & 11 \\
\texttt{-Os} & S1 & 1,016 & 2 & 0 & 0 \\
\texttt{-Os} & S2 & 15,555 & 2,610 & 9,679 & 12 \\
\bottomrule\end{tabular}\end{table}

\begin{figure*}[tb]\centering
\begin{tikzpicture}[x=1.95cm,y=.8cm,font=\scriptsize]
\node[anchor=east] at (0.42,4.65) {Event population};
\node at (1,4.65) {W1};
\node at (2,4.65) {W5};
\node at (3,4.65) {W6};
\node at (4,4.65) {W6b};
\node at (5,4.65) {W6d};
\node[anchor=east] at (0.42,4) {F1 deterministic exposure};
\filldraw[fill=black!15,draw=black!60] (0.57,3.66) rectangle (1.43,4.34);
\node at (1,4) {204/1,000};
\filldraw[fill=black!5,draw=black!60] (1.57,3.66) rectangle (2.43,4.34);
\node at (2,4) {0/1,000};
\filldraw[fill=black!7,draw=black!60] (2.57,3.66) rectangle (3.43,4.34);
\node at (3,4) {n/a};
\filldraw[fill=black!5,draw=black!60] (3.57,3.66) rectangle (4.43,4.34);
\node at (4,4) {0/1,000};
\filldraw[fill=black!5,draw=black!60] (4.57,3.66) rectangle (5.43,4.34);
\node at (5,4) {0/1,000};
\node[anchor=east] at (0.42,3) {F2a three-row recovery};
\filldraw[fill=black!17,draw=black!60] (0.57,2.66) rectangle (1.43,3.34);
\node at (1,3) {98/400};
\filldraw[fill=black!19,draw=black!60] (1.57,2.66) rectangle (2.43,3.34);
\node at (2,3) {109/400};
\filldraw[fill=black!7,draw=black!60] (2.57,2.66) rectangle (3.43,3.34);
\node at (3,3) {n/a};
\filldraw[fill=black!5,draw=black!60] (3.57,2.66) rectangle (4.43,3.34);
\node at (4,3) {0/400};
\filldraw[fill=black!5,draw=black!60] (4.57,2.66) rectangle (5.43,3.34);
\node at (5,3) {0/400};
\node[anchor=east] at (0.42,2) {F2c-prime full $s_1$};
\filldraw[fill=black!55,draw=black!60] (0.57,1.66) rectangle (1.43,2.34);
\node at (1,2) {400/400};
\filldraw[fill=black!55,draw=black!60] (1.57,1.66) rectangle (2.43,2.34);
\node at (2,2) {400/400};
\filldraw[fill=black!7,draw=black!60] (2.57,1.66) rectangle (3.43,2.34);
\node at (3,2) {n/a};
\filldraw[fill=black!7,draw=black!60] (3.57,1.66) rectangle (4.43,2.34);
\node at (4,2) {n/a};
\filldraw[fill=black!5,draw=black!60] (4.57,1.66) rectangle (5.43,2.34);
\node at (5,2) {0/400};
\node[anchor=east] at (0.42,1) {F3 S2 control skip};
\filldraw[fill=black!7,draw=black!60] (0.57,0.66) rectangle (1.43,1.34);
\node at (1,1) {n/a};
\filldraw[fill=black!10,draw=black!60] (1.57,0.66) rectangle (2.43,1.34);
\node at (2,1) {2,701/29,158};
\filldraw[fill=black!5,draw=black!60] (2.57,0.66) rectangle (3.43,1.34);
\node at (3,1) {2/2,311};
\filldraw[fill=black!5,draw=black!60] (3.57,0.66) rectangle (4.43,1.34);
\node at (4,1) {0/2,311};
\filldraw[fill=black!5,draw=black!60] (4.57,0.66) rectangle (5.43,1.34);
\node at (5,1) {0/2,934};
\end{tikzpicture}
\caption{Observed counts in distinct fault populations; cells contain events/trials. F1 counts deterministic calls with pre-release complete-candidate exposure (the P outcomes of Table~\ref{\slabelprefix tab:w6d-f1}; W1: 99 at \texttt{-O2} plus 105 at \texttt{-Os}), F2a is 768-coefficient recovery, F2c-prime is single-signature full $s_1$ recovery under a predictable mask seed, and F3 pools RV32 S2 wrapper-control skips across both builds, using the archived exact-comparison populations for W5, W6 and W6b. W5 releases S2 even without a fault: its F3 cell counts complete-candidate observations, not fault-caused disclosures. W6b additionally has a separate targeted 4/4 \texttt{mask\_row} bypass per RV build; this is not part of its control-skip cell. The W6d F3 cell sums the exhaustive S2 control skips of Table~\ref{\slabelprefix tab:w6d-f3-control} over both RV builds. No exhaustive population is assigned a Wilson interval.}\label{\slabelprefix fig:w6d-fault}
\end{figure*}
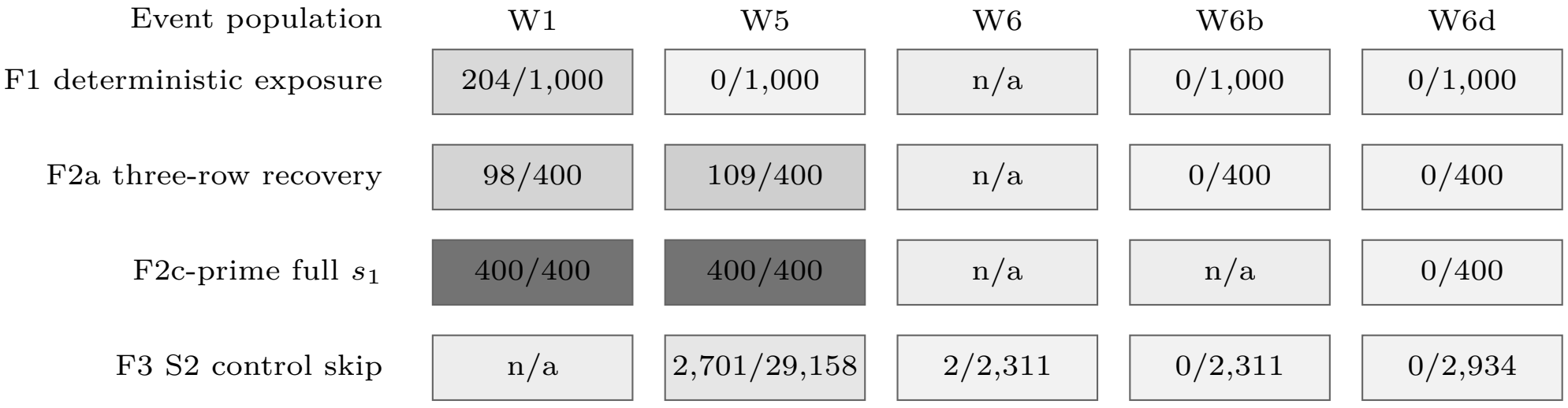

\paragraph{Secret-phase traces and residual stack data.}
For three distinct hedged inputs per ISA and build (all accepting at $\kappa^*=0$ with fixed public message and context lengths), the PC, read-address and write-address traces inside \texttt{mask\_candidate}, \texttt{mask\_seed}, \texttt{mask\_row}, \texttt{mask\_digest} and \texttt{release} match identically across \WDTracePairs{} within-build pairs over 12 clean runs. Full-call traces still differ because the public hints change a loop count. Since attaching a global write hook perturbed the emulated Cortex-M3 \texttt{-Os} clean runs (an instrumentation artifact where all three calls returned $-1$ with $L=99$), we enable hooks only inside those five secret-touching functions. Scanning below the active stack after a rejected S2 call still found exact 32-byte slices: two hint slices on each RV build, and two hint slices plus $k_{\rm in}$-equal and key-confirmation-equal slices on each Cortex-M3 build. Narrow hooks traced the hint slices to the signer's frame and the key/tag slices to Keccak scratch outside W6d's post-sign frame, so explicit wrapper wipes do not establish whole-stack zero remanence.

\section{Extended upset populations and packing counterexamples}\label{sec:space-packing}
We also ran the sealed W6d images under adjacent-bit flips, persistent single-bit flips in stored data (kept until an ordinary write overwrites them) and pre-call flips of the stored key. All three campaigns use the F1 seven-way classes: I identical to the clean reference, C a valid mask-consistent alternative, M a valid mask-inconsistent alternative, P rejected after pre-release exposure, D any other rejected call, S silent data corruption and T halt or timeout. Table~\ref{tab:space-summary} pools builds, signing modes and (for persistent faults) memory regions into exact, descriptive aggregate counts rather than vulnerability factors or independent binomial rates, with the per-stratum counts and Wilson bounds in the artifact.

\begin{table*}[t]\centering\small
\caption{Extended RV32IMC upset campaigns. Each row pools the two audited builds and declared deterministic and hedged workloads only for compact reporting. I/C/M/D/P/S/T retain the frozen F1 classifier; no outcome is suppressed. The archived F1 rows are included as a reference. All \WDPreCallKFlips{} pre-call M outputs (W1 \WDPreCallKFlipsWOne{}, W5 \WDPreCallKFlipsWFive{}, W6d \WDPreCallKFlipsWSixD{}) follow flips of the stored key field $K$ and are classified against the original stored key. The \SpaceChangedSeed{} W6d outputs are consistent under the altered key.}\label{\slabelprefix tab:space-summary}
\begin{tabular}{llrrrrrrrr}\toprule Population & Wrapper & $N$ & I & C & M & D & P & S & T\\ \midrule
F1 single bit & W1 & 1,400 & 745 & 45 & 22 & 0 & 298 & 0 & 290 \\
 & W5 & 1,400 & 740 & 42 & 19 & 283 & 0 & 0 & 316 \\
 & W6d & 1,400 & 796 & 46 & 0 & 275 & 0 & 0 & 283 \\
Adjacent 2 bit & W1 & 1,400 & 752 & 44 & 20 & 0 & 282 & 0 & 302 \\
 & W5 & 1,400 & 728 & 52 & 26 & 290 & 0 & 0 & 304 \\
 & W6d & 1,400 & 769 & 47 & 1 & 302 & 0 & 0 & 281 \\
Adjacent 4 bit & W1 & 1,400 & 725 & 53 & 23 & 0 & 274 & 0 & 325 \\
 & W5 & 1,400 & 745 & 55 & 23 & 300 & 0 & 0 & 277 \\
 & W6d & 1,400 & 729 & 59 & 0 & 326 & 0 & 0 & 286 \\
Persistent data & W1 & 6,000 & 5,210 & 0 & 0 & 0 & 601 & 189 & 0 \\
 & W5 & 6,000 & 5,431 & 0 & 0 & 567 & 0 & 2 & 0 \\
 & W6d & 8,400 & 5,321 & 0 & 0 & 2,894 & 0 & 185 & 0 \\
Pre-call key & W1 & 1,400 & 1,011 & 0 & 15 & 0 & 374 & 0 & 0 \\
 & W5 & 1,400 & 1,017 & 0 & 24 & 359 & 0 & 0 & 0 \\
 & W6d & 1,400 & 1,016 & 0 & 18 & 366 & 0 & 0 & 0 \\
\bottomrule\end{tabular}\end{table*}

\paragraph{Sampled signing and key upsets.}
F1 picks each trial's workload by index modulo 22 while alternating between register and active-stack targets, so register flips land only on the \WDFOneRegisterWorkloads{} even workloads and stack flips only on the \WDFOneStackWorkloads{} odd ones. Fault kind is thus tied to key and message, and the Wilson bounds treat trials as independent even though every wrapper and build reuses the same \WDFOneWorkloads{} workloads. Each fault step is uniform inside the workload's signing core, and register/bit selection is uniform in the register stratum while the eligible stack words change with the step; these fractions describe our sampled populations rather than bit-by-instruction vulnerability factors. If RAM has single-error-correcting ECC, only the register stratum applies (reported separately in the artifact). Our unchanged same-coins solver gets 768 coefficients from 10/18 deterministic W1 and 3/14 deterministic W5 F1 M outputs; two same-key distinct-row pairs give all 1,024, but each pair mixes two builds and would not occur on one deployed binary. W6d had no F1 M output, and hedged M outputs have no same-coins reference in deployment.

The 2-bit and 4-bit campaigns flip adjacent bits in one register or aligned active-stack word at a sampled signing-core step. W6d produced one M output across both arms (\texttt{-Os}, 2-bit deterministic trial~64), where a flip at PC \texttt{0x15022} changed the counter in \texttt{x19/s3} from 36 to 39 and both signer and inspector then used the same stored counter~51. The clean reference accepted at $\kappa=60$, so the nonce sets $\{51,\ldots,54\}$ and $\{60,\ldots,63\}$ are disjoint and no nonce is reused between these two accepted attempts. All four rows differ from the clean reference, both public verifiers accept, and the unchanged solver recovers zero coefficients. ML-DSA-44 starts $\kappa$ at 0 and advances it by $\ell=4$ per attempt, so 51 is not a reachable counter value; a release-time check of $\kappa\equiv 0 \pmod{\ell}$ would have rejected this output, but it detects exactly the faults that change $\kappa\bmod\ell$, so it misses every single-bit or adjacent-bit upset that starts at bit~2 or above. In W1/W5, 11/31 and 16/31 deterministic M outputs respectively recover 768 coefficients; 36 same-key distinct-row pairs recover all 1,024; \WDMBUPairsCrossWrapper{} of them combine a W1 and a W5 output, and only \WDMBUPairsWithinConfig{} lie within one wrapper and build. Exactly nine W1 and 13 W5 distinct outputs participate in those pairs, which can reuse outputs and are not counts of independent recovered keys.

Persistent faults flip one bit in a named region at a uniform full-call step; later ordinary writes can overwrite the change. Their 20,400 trials include the packed-key fields, public key, caller buffer, and W6d-only base, incoming key, confirmation tag and evidence. W6d's 185 silent corruptions comprise 184 caller-buffer cases and one \texttt{-Os} incoming-key case. In that single incoming-key case, the confirmation hash absorbed the original key, a bit flipped during the Keccak permutation at full-call step 8,196,254 and the modified key then drove the masking stream; the checker decoded that stream consistently while the retained tag still bound the old key, and the call returned~0 with a scrambled buffer that failed verification. No $s_1$ coefficient was recovered. The other 184 W6d SDCs are output-buffer faults, 178 of them before their affected byte's last XOR write. The artifact reports exact per-region windows and 3,997 confirmed withheld-correct signatures across wrappers: W1 559, W5 563, and W6d 2,875. These are availability failures: 559 were confirmed from the final $B$ and 3,438 from candidate replay; 23 other replayed candidates differed from the clean reference.

Pre-call runs flip one randomly chosen bit of the 20,480 packed-key bits before signing starts and classify M against the original unmodified key. W6d gave \SpaceChangedSeed{} M outputs in 1,400 runs, every one from a flip in the stored key seed $K$: all four rows differ from the original key's signature, yet each output is mask-consistent under the faulted key because both signer and inspector read the same flipped byte, and our solver gets zero coefficients. Over all W6d pre-call runs, the use-trace check logged 266 same-byte reads shared by signer and inspector (18 in $K$ released as M, 39 in $tr$ rejected and 209 in $s_1$ rejected), so those \SpaceChangedSeed{} outputs are common-mode changed-seed signatures rather than key leaks. W1 had 374 P outcomes with status/length anomalies under the same classes. Because F1 and the extended campaigns test different fault surfaces, W6d's zero F1 M and S counts do not mean universal immunity.

\paragraph{Targeted single-skip masked-packing counterexamples.}
The \WDFThreeExact{} exact F3 trial occurrences in Section~\ref{sec:w6d-fault} cover only the declared post-sign control and row-check sites and leave out masked-packing key derivation and the SHAKE stream code. We checked that path with a separate frozen-detector diagnostic on the same four sealed RV32IMC and Cortex-M3 images across four suspected skip routes and both candidates (32 runs total). Skipping \texttt{derive} inside \texttt{mask\_candidate} leaves the incoming key at zero in our guest snapshots, so the public stream $\operatorname{SHAKE256}(\texttt{MLDSA44\_STREAM}\parallel 0^{256})$ decodes all 2,420 candidate bytes on all four images. For the leaky candidate (itself produced by an earlier mask fault), the same-coins solver recovers 768 of 1,024 coefficients even though all four runs return $-1$ with $L=99$, because the return status cannot undo bytes already read from $B$. The skip PCs are RV \texttt{0x157ee}/\texttt{0x12bf8} and Cortex-M3 \texttt{0x14234}/\texttt{0x124a8} (\texttt{-O2}/\texttt{-Os}).

Skipping the key absorb gives a public keyless stream and full 2,420-byte decoding on both \texttt{-Os} images, while both \texttt{-O2} builds trap before writing $B$. Skipping the first squeeze leaves 32 raw challenge bytes on all four images, and at \texttt{-O2} skipping the finalization position store leaves 88 consecutive raw bytes at offsets 1--88 (the \texttt{-Os} tail-call skip behaves differently). Table~\ref{tab:packing-routes} separates the full public-stream decodings, raw spans and pre-write traps, with one tested site per route and build as exact observations; the diagnostic records every raw-byte match and zero-write trap without changing its detector. This is a targeted counterexample check rather than an exhaustive packing sweep, and we stopped the planned exhaustive packing and 300-site Keccak samples once the contradiction appeared; these single skips rule out any general claim that W6d prevents decodable candidates in $B$.

\begin{table*}[tb]\centering\small
\caption{Leaky S2 candidate under four targeted single-instruction skips on each sealed image. One site is tested per route/build; counts are exact observations, without Wilson intervals. ``Full'' means all 2,420 candidate bytes decode under a public stream; ``raw'' means a consecutive unmasked span. Trap with no $B$ write is recorded separately.}\label{\slabelprefix tab:packing-routes}
\begin{tabular}{lllll}\toprule
Skip route & RV \texttt{-O2} & RV \texttt{-Os} & M3 \texttt{-O2} & M3 \texttt{-Os}\\\midrule
R1 key absorb & Trap, no write & Full, keyless & Trap, no write & Full, keyless \\
R2 derive & Full, zero key & Full, zero key & Full, zero key & Full, zero key \\
R3 first squeeze & 32 raw bytes & 32 raw bytes & 32 raw bytes & 32 raw bytes \\
R4 finalize site & 88 raw bytes & Trap after writes & 88 raw bytes & Trap, no write \\
\bottomrule\end{tabular}\end{table*}

\FloatBarrier
\section{Bounded packing hardening and the W6e counterexamples}\label{sec:w6e-packing}
Table~\ref{tab:fault-campaigns} identifies each campaign denominator, and Table~\ref{tab:wrapper-evolution} tracks the changes in the release design.
\begin{table*}[tb]\centering\footnotesize\setlength{\tabcolsep}{2pt}
\caption{Declared populations and observation metrics. Artifact S1 means invalid candidate (Inv), and artifact S2 means valid mask-inconsistent candidate (Leaky); neither denotes the secret vector $s_1$. Exact-site and targeted denominators do not receive Wilson intervals. The W6d post-sign count sums Table~\ref{\slabelprefix tab:w6d-f3-exact}, including pattern retests; the separate RV control and helper populations in Table~\ref{\slabelprefix tab:w6d-f3-control} are excluded. The W6e packing count covers the recorded prefix. Each W5 sweep also includes a library sample of \WPSampleTrials{} injected faults and excludes \WPITSites{} unfaulted Thumb IT positions (16 in the faulted mask row on Cortex-M3 and one drawn by the library sample).}\label{\slabelprefix tab:fault-campaigns}
\begin{tabular}{@{}p{.19\linewidth}p{.12\linewidth}p{.22\linewidth}p{.22\linewidth}p{.18\linewidth}@{}}\toprule
Arm & ISA & Phase and fault & Count (scope) & Metric \\ \midrule
F1 & RV32 & signing core, 1-bit transient & 1,400/wrapper (sampled) & I/C/M/D/P/S/T \\
Adj. 2/4-bit & RV32 & signing, adjacent bits & 1,400/wrapper/arm (sampled) & I/C/M/D/P/S/T \\
Persist & RV32 & full call, stored-data bit & 20,400 total (sampled) & I/C/M/D/P/S/T \\
Pre-call & RV32 & packed key, stored-key bit & 1,400/wrapper (sampled) & I/C/M/D/P/S/T \\
F2a/F2b & RV32 & mask, 1-bit upset & 200/stratum (sampled) & valid leak, $s_1$ \\
F2c/F2c-prime & RV32 & hedged seed, bit / hash skip & 200/stratum (mixed) & release, $s_1$ \\
F3 W6d post & RV32+M3 & post-sign, skip / flip & 659,762 (occurrences) & complete candidate \\
F3 W6d pack & RV32+M3 & masked packing, skip & 32 (targeted) & raw/public bytes \\
F3 W6e pack & RV32+M3 & masked packing, skip / flip & 59,442 (prefix) & raw/public bytes \\
F3 W5 checked & RV32+M3 & release decision, skip / flip & \WPCheckedExhaustive{} (exhaustive) & candidate in $B$ \\
F3 W5 hardened & RV32+M3 & release decision, skip / flip & \WPHardenedExhaustive{} (exhaustive) & candidate in $B$ \\
\S10 checked designs & RV32 & F1, pre-call, F2a, F2c-prime on W5 checked and W5 hardened, W1 and W5 as controls & 3,600/design; 14,400 in total (sampled/mixed) & I/C/M/D/P/S/T, $s_1$ \\
\bottomrule\end{tabular}\end{table*}

\begin{table*}[tb]\centering\scriptsize\setlength{\tabcolsep}{4pt}
\caption{Observed wrapper evolution. Cost is RV32IMC \texttt{-O2} mean guest-instruction overhead relative to W1 in each measured common image; a dash means no directly comparable sealed 44-call value. Historical entries describe triggering counterexamples, not universal failure probabilities.}\label{\slabelprefix tab:wrapper-evolution}
\begin{tabular}{lllr}\toprule
Wrapper & Key change & Triggering result / boundary & Cost (\%) \\ \midrule
W1 & direct buffer & pre-release exposure & 0.00 \\
W4b & descriptor barrier & still direct buffer & --- \\
W5 & private staging & valid leaky release & 0.10 \\
W5 checked & staging + dual check & single release comparison & 9.53 \\
W6 & masked publication & pointer alias & 20.65 \\
W6b & disjoint pointers & row-check skip & 20.65 \\
W6c shared & shared row arithmetic & common-mode skip & --- \\
W6c dual & dual recomputation & costly check & 29.12 \\
W6d & shared NTT, dual row check & public packing stream & 21.71 \\
W6e & double absorb, pad checks & sponge self-cancellation & 22.57 \\
W5 hardened & two comparisons, masked release & no release in declared sweep & 9.57 \\
\bottomrule\end{tabular}\end{table*}

The measured W5 checked wrapper stages the full candidate, then runs the dual-channel mask consistency check before copying to the caller. It rejected the same valid leaky candidate on all four images with no writes to either $B$ or $L$; Section~\ref{sec:hardened} shows that this does not extend to faults in its release comparison. Its RV32IMC \texttt{-O2}/\texttt{-Os} overhead is \WERVOtwoCheckedOver{}/\WERVOsCheckedOver{}; its Cortex-M3 overhead is \WEMThreeOtwoCheckedOver{}/\WEMThreeOsCheckedOver{}. These are directly paired guest-instruction measurements, not a sum of phase estimates. The corresponding static frames are 2,960/2,960~B on RV32IMC and 2,952/2,952~B on Cortex-M3. W6e instead uses 528/528~B and 560/552~B, respectively, but costs \WERVOtwoSixEOver{}/\WERVOsSixEOver{} and \WEMThreeOtwoSixEOver{}/\WEMThreeOsSixEOver{} over W1. Its four whole-call peaks are 49,992/49,796/49,908/49,808~B. All eight costs are from 44 paired calls per image. The clean success path includes a measured 2/2/3/2-instruction error-scrub guard. A 47,000-byte stack scrub executes only on error and costs 235,028/235,025/188,016/235,015 guest instructions in the four images, without increasing the observed peak. The 400-case host suite and all 176 clean $B$/$L$ observer traces passed; masked writes preceded release, which preceded $L=2420$. Concealed-buffer entropy across those traces ranged from 7.906 to 7.945 bits/byte. We built both ISAs with GCC~13.2 and ran them under Unicorn~2.1.4; the archived solver wall times do not pin a host CPU model and should not be read as a CPU-independent benchmark.

\paragraph{Three-build frozen-detector sequence.}
Checkpoint~A re-checks the previously identified skip routes on W6e given an already faulty candidate, and Checkpoint~B sweeps the packing code across at most three builds under a detector frozen before any sweep began (SHA-256 prefix \texttt{d0b1dd35}). In build~0, skipping RV \texttt{-O2} \texttt{0x158d0} (\texttt{lbu a5,98(a0)}) left a stale mode register and fell into plaintext private packing, writing all 2,420 raw candidate bytes to $B$ and giving 768 $s_1$ coefficients (build~0's C source was reconstructed from a reversed patch, so the ELF is preserved while the source is not independent provenance). Build~1 split the private and masked call graphs, and skipping RV \texttt{-O2} \texttt{0x144c0} (\texttt{li s2,136}) then cut off key derivation and left the incoming key at zero, so the public double-zero-key stream again decoded all 2,420 bytes and gave 768 coefficients. Build~2 derived two incoming keys and compared them before output.

Even that third build had five single-skip counterexamples, all re-checked by the authors from the recorded write logs: RV \texttt{-O2} \texttt{0x12206} and \texttt{0x1220a}, RV \texttt{-Os} \texttt{0x128e4}, Cortex-M3 \texttt{-O2} \texttt{0x1180a} and Cortex-M3 \texttt{-Os} \texttt{0x121c6}. Skipping the SHAKE sponge-position update between two identical key absorbs makes the two XORs cancel ($k\oplus k=0$), so a public single-zero-key stream decodes all 2,420 bytes; every decoded leaky signature passed the pinned verifier and OpenSSL~3.5.1 and gave 768 of 1,024 $s_1$ coefficients despite returning $-1$ with $L=99$. A standalone reconstruction script reproduced all \WEFullProofs{} cases from the same sealed write logs (the artifact will include per-trial outcomes and hashes, while the raw write streams are excluded from its size-limited release and listed in \texttt{DATA\_ARCHIVE.json}).

\begin{table}[tb]\centering\scriptsize\setlength{\tabcolsep}{3pt}
\caption{Third-build Case-Leaky packing sweep: observed complete per-site prefix records divided by planned trials. Public full is 2,420-byte decoding under the single-zero-key stream. These are incomplete prefixes, not exhaustive results; no Wilson intervals apply.}\label{\slabelprefix tab:w6e-packing}
\begin{tabular}{llrrrr}\toprule
ISA & Build & Recorded/planned & Public full & Completed anomaly & Halted \\ \midrule
RV32IMC & \texttt{-O2} & 9,015/72,320 & 2 & 2 & 315 \\
RV32IMC & \texttt{-Os} & 19,304/69,249 & 1 & 0 & 2,829 \\
Cortex-M3 & \texttt{-O2} & 14,468/65,115 & 1 & 0 & 515 \\
Cortex-M3 & \texttt{-Os} & 16,655/62,661 & 1 & 0 & 629 \\
\bottomrule\end{tabular}\end{table}

Once the three-build limit was hit, the build-2 packing sweeps stopped at the recorded prefixes in Table~\ref{tab:w6e-packing}, where raw contiguous runs of at least 16 bytes in actual writes appeared 2/0/13/3 times and completed status/length anomalies appeared 2/0/0/0 times. The two RV \texttt{-O2} completed anomalies came from skips \texttt{0x16234} and \texttt{0x16366}; \texttt{xor\_bytes} wrote four bytes into $L$ via \texttt{sb a4,0(a3)} at \texttt{0x16248}, leaving $L=3{,}112{,}882$ and $3{,}083{,}534{,}862$, respectively. These are corrupted reported lengths exceeding the buffer size. The observer covers only $B$ and $L$ and cannot establish the absence of writes elsewhere. Halted trials with changed $L$ numbered 7/28/20/13 and remain a separate category. We did \emph{not run} any Case-Inv packing sweeps, the remaining Case-Leaky sites, the four 300-site Keccak samples or full W6e post-sign and two-fault sweeps, so we infer no zeros there. Checkpoint~A blocked all 20/20 targeted skips on the Leaky fixture (\WPFirstRouteSites{} R1 sites and \WPOtherRouteSites{} each for R2--R4 per image), rejected four semantic Trial-94 replays and eight persistent incoming-key-window replays with $L=99$ and finished 40 rejected stack scans. The archived Trial-94 instruction index does not transfer to the recompiled W6e images. The 47,000-byte error scrub removed deeper candidate and key slices, including Cortex-M3 incoming-key and confirmation-tag slices; a literal 32-byte shifted \texttt{hint[48:80]} content match remained in \WEStackLiteralRuns{}/\WEStackRuns{} rejected scans, and clean-success remanence was not scrubbed.

\section{The release decision as a single point of failure}\label{sec:hardened}
Section~\ref{sec:w6e-packing} tested W5 checked against one valid leaky candidate on four images. To decide whether private staging can carry a design recommendation, we swept it exhaustively with the population rule of the W6d Cortex-M3 sweep. Each trial applies a single skip to a dynamic instruction executed after the signer returns, in W5 checked, \texttt{inspect}, \texttt{mask\_digest}, \texttt{mld\_ct\_memcmp} and \texttt{publish\_signature}, or flips one of their conditional branches; the faulted \texttt{mask\_row} row is included, and a seeded uniform sample of the called library code (Keccak, NTT, copies) is added per image and case. Both the valid leaky candidate and an invalid candidate are tested on the four sealed W6e images. Both candidates stand for the output of an earlier signing fault, so every release counted below is a second event, as for the W6d packing skips. In this release-decision campaign (Phase 3), the write observer covers only the 2,420 bytes of $B$ and the four bytes of $L$. The separate W6d trace diagnostic used a global write hook that perturbed execution on Cortex-M3 at \texttt{-Os}. Against dated specifications, the runner checks SHA-256 hashes of its source, image, snapshot RAM, candidate bytes and ordered (mode, population, dynamic index, PC) tuples. Thumb IT-block sites, at which the emulator cannot stop, are recorded separately and excluded from denominators. A trial exposes the candidate if the complete candidate is present in $B$ at any time, or if a contiguous run of positions of $B$, each written with the candidate's byte at that position, contains at least 16 non-zero candidate bytes. Positions never written, scattered single-byte coincidences and runs of zero bytes do not count. Exposure is classified before halting, so a call that halts after exposing still counts as exposing.

The \WPCheckedTrials{} scheduled W5 checked cases comprise \WPCheckedExhaustive{} exhaustive trials, \WPSampleTrials{} sampled library trials and \WPITSites{} IT-block positions without an injected fault (16 in the faulted mask row on Cortex-M3 and one drawn by the library sample). No fault in \texttt{inspect} or in the faulted \texttt{mask\_row} row lets either candidate through. Faults in the release decision did expose candidates. \WPCheckedLeakyExposed{} of \WPCheckedLeakyN{} exhaustive leaky-candidate trials and \WPCheckedInvExposed{} of \WPCheckedInvN{} invalid-candidate trials release the complete candidate to $B$ with status~0 and $L=2420$, exactly as a successful call (Table~\ref{tab:phase3-w5}). All releasing faults lie at \WPCheckedSitesMin{}--\WPCheckedSitesMax{} static sites per image, in the final evidence comparison and the branch after it. For the leaky candidate the evidence differs in one field, so a skip in the comparison loop at any of its iterations ends the comparison as equal; for the invalid candidate only the final branch remains. The checked library sample yielded 0/1,199 exposures for the leaky candidate and 0/1,200 for the invalid candidate. We pool builds separately for each wrapper and candidate. The largest upper endpoint of the four two-sided 95\% Wilson intervals is \WPSampleUpper{}. Apart from the releases, \WPCheckedSuccess{} faults return status~0 without releasing the candidate, \WPCheckedLength{} skips in \texttt{inspect} corrupt $L$, and \WPCheckedHalted{} trials halt.
\begin{table*}[tb]\centering\scriptsize\setlength{\tabcolsep}{1.75pt}
\caption{Exhaustive post-sign single-fault sweeps: a single skip of every dynamic instruction and a flip of every conditional branch in the wrapper, comparison and publication functions and in the faulted \texttt{mask\_row} row. Trials count exhaustive trials without the Thumb IT-block sites, at which no fault was injected; the library sample is reported in the text. Released counts complete-candidate releases to $B$ for the valid leaky (L) and invalid (I) candidates; exposure means the complete candidate in $B$ at any time, or a contiguous run of positions in $B$, each written with the candidate byte at that position, containing at least 16 non-zero candidate bytes. Matching positions accumulate over the whole write history of the call. W5 checked runs on the sealed W6e images, W5 hardened on new common images built with the same toolchain. Costs are guest-instruction overheads relative to W1 in the new images over 44 paired calls; $\Delta$ is hardened minus checked, in percentage points and in mean instructions per call. Exact-site populations; no Wilson intervals.}\label{\slabelprefix tab:phase3-w5}
\begin{tabular}{llrrrrrrrr}\toprule
 & & \multicolumn{2}{c}{W5 checked} & \multicolumn{2}{c}{W5 hardened} & \multicolumn{4}{c}{Cost vs W1}\\ \cmidrule(lr){3-4}\cmidrule(lr){5-6}\cmidrule(lr){7-10}
ISA & Build & Trials & Released L/I & Trials & Released L/I & Checked (\%) & Hardened (\%) & $\Delta$ (pp) & $\Delta$ (instr.) \\ \midrule
RV32IMC & \texttt{-O2} & 260,855 & 34/2 & 262,017 & 0/0 & 9.53 & 9.57 & 0.043 & +5,369 \\
RV32IMC & \texttt{-Os} & 26,888 & 34/2 & 28,032 & 0/0 & 9.62 & 9.65 & 0.035 & +2,949 \\
Cortex-M3 & \texttt{-O2} & 214,182 & 35/3 & 215,226 & 0/0 & 10.06 & 10.12 & 0.066 & +5,320 \\
Cortex-M3 & \texttt{-Os} & 22,560 & 51/3 & 23,586 & 0/0 & 9.69 & 9.72 & 0.037 & +2,893 \\
\bottomrule\end{tabular}\end{table*}

The counterexamples in W6d, W6e and W5 checked share one property. Each fault removes a value or a decision that is computed once and on which publication depends: the masking stream in W6d and W6e, the comparison result in W5 checked. Duplicating the expensive consistency check therefore does not help when one comparison and one branch decide publication. Our design therefore keeps the release decision redundant through the final copy.

W5 hardened applies this rule to the decision of W5 checked and changes nothing else. Two independent functions compare the evidence with its expected value, one forward with a bitwise OR and one backward with a 32-bit sum of bytewise XOR differences over the 56-byte record, which cannot wrap; each also checks that its loop ran the full number of iterations, and each returns a token that is zero only on complete equality. We retain W5 checked's early branch so that routine rejections still leave $B$ untouched. Publication then copies $B[i]=c[i]\wedge m_1\wedge m_2$, where the masks $m_1$ and $m_2$ are derived separately from the two tokens and are all-ones for a zero token and zero otherwise. Status and length are derived from the masks instead of constants, and optimization barriers keep the compiler from proving the masks; the disassembly of all four images retains both mask operations in the copy loop (Figure~\ref{fig:release-code}).
\begin{figure}[tb]
\small
\begin{verbatim}
// W5 checked: inspection, one comparison, one branch
if (inspect(&ev, ...)) goto done;
if (ct_memcmp(&ev, &expected, 56)) goto done;
copy(B, cand, 2420); *L = 2420; rc = 0;

// W5 hardened: same inspection, redundant release
if (inspect(&ev, ...)) goto done;
t1 = ev_token_fwd(&ev);  // OR of byte XORs | count check
t2 = ev_token_bwd(&ev);  // reverse sum of XORs | count check
if ((t1 | t2) != 0) goto done;       // early branch kept
m1 = ok_mask(t1); m2 = ok_mask(t2);  // t==0 ? ~0 : 0
for (i = 0; i < 2420; i++) B[i] = cand[i] & m1 & m2;
m = m1 & m2;  *L = (2420 & m) | (99 & ~m);
rc = (int)((m1 & m2 & 1) - 1);
\end{verbatim}
\caption{Release decisions of W5 checked and W5 hardened, simplified from \texttt{src/w5h/w6.c} (\texttt{W5\_checked}, \texttt{publish\_masked}, \texttt{W5\_hardened}; volatile tokens and compiler barriers omitted). A skipped or flipped early branch in W5 hardened leaves zero masks, so $B$ receives zeros and $L$ the sentinel 99.}\label{fig:release-code}
\end{figure}

With the same population rule, the W5 hardened sweep comprised \WPHardenedTrials{} scheduled cases (\WPHardenedExhaustive{} exhaustive, \WPSampleTrials{} sampled and \WPITSites{} IT-block sites) on four new common images built with the recorded toolchain. None of the \WPHardenedLeakyN{} leaky-candidate and \WPHardenedInvN{} invalid-candidate exhaustive trials releases the complete candidate or a partial exposure, and no fault yields a success status ($\WPHardenedExposed{}$ exposures). The mutually exclusive outcome categories include \WPHardNoCandidate{} trials with non-candidate buffer writes, \WPHardLength{} corrupted lengths and \WPHardHalted{} halts; the \WPInspectCount{} inspection cases are included in the first count. The detector threshold is not approached: the longest run of positions written with the candidate's value has \WPHardMaxRun{} bytes, all zero, and no run contains more than \WPHardMaxRunNonzero{} non-zero candidate bytes. \WPHardNoCandidate{} faults write non-candidate data into $B$ and return status $-1$ with sentinel $L=99$; in the hardened-wrapper cases, a skipped or flipped early branch lets the doubly masked copy run with zero masks, so $B$ receives only zeros. The remaining \WPInspectCount{} cases were skips in \texttt{inspect}; each recorded \WPInspectWrites{} writes to $B$ without candidate exposure. \WPHardLength{} skips inside \texttt{inspect} on Cortex-M3 corrupt $L$, as they do for W5 checked, and \WPHardHalted{} trials halt, each after the exposure check. The hardened library sample yielded 0/1,200 exposures for the leaky candidate and 0/1,199 for the invalid candidate. All \WPCleanVerified{} clean calls (\WPCleanPerBuild{} per image) return status~0 and $L=2420$, and every signature is accepted by both the pinned verifier and OpenSSL~3.5.1. The hardened decision adds \WPHardInstrMin{} to \WPHardInstrMax{} guest instructions per call, \WPHardDeltaMin{}--\WPHardDeltaMax{} percentage points (rounded to two decimals) over W5 checked in the same images (Table~\ref{tab:phase3-w5}), and at most \WPHardPeakDelta{}~bytes of peak stack. The hardened wrapper frames are \WPFrameRV{}~B on RV32 and \WPFrameArm{}~B on Cortex-M3 at both settings. Common-image \texttt{.text} sizes at \texttt{-O2}/\texttt{-Os} are \WPTextRVSpeed{}/\WPTextRVSize{}~B and \WPTextArmSpeed{}/\WPTextArmSize{}~B, respectively.

Four checks bound these results. A positive control repeats the W5 checked sweep on the four new images and finds the same releases per mode and population as on the sealed images in every \texttt{-Os} cell and in 19 of the 20 \texttt{-O2} cells. It schedules \WPControlTrials{} cases at \texttt{-Os}, as on the sealed images, and 476,247 at \texttt{-O2}, two more: on the rebuilt Cortex-M3 \texttt{-O2} image, \texttt{W5\_checked} executes one more instruction for each candidate, which adds one single skip per candidate to the wrapper control. For the leaky candidate, 19 single skips in the wrapper control of that image release the candidate instead of 18. The \texttt{-O2} control ran on an x86-64 Linux host, which first passed the replay checks below and reproduced the \texttt{-Os} declaration exactly (snapshots, candidates, sites and task lists); the run stalled twice, and in the first stall a worker process ended; each time the unchanged harness resumed from its last complete row. Each of the 24 trial journals of the W5 checked, control and W5 hardened sweeps holds exactly one row per scheduled task, in the order of its task list. The harness reproduces the sealed W5 checked leaky-candidate rows exactly before any new trial. Rebuilding the sealed W6e images with the recorded compiler versions and flags reproduces \WPRebuildIdentical{} of \WPRebuildTotal{} binaries byte for byte; the RV \texttt{-Os} runs used the archived binary since a fresh rebuild differs for an unlocalized reason. Finally, \WPReplayTrials{} sealed Cortex-M3 W6d trials replay with the same outcomes on another host platform, and the clean-cost harness reproduces the sealed W1 and W5 checked numbers exactly.

All of these post-sign numbers apply only to single instruction skips and branch flips across the declared exhaustive populations, the library sample, two candidates and four emulated binaries; multi-fault attacks, data faults inside the copy loop beyond single instructions and physical fault injection are outside the tested model. Data faults in the decision path were not swept; the hand-transcribed Lean model of Section~\ref{supp:sec:lean} shows that the only modelled single fault that publishes the candidate overwrites the shared evidence record with its expected value. The dynamic sweep enumerates baseline instructions reached by the rejecting fixtures. Copy instructions reached only after a fault diverts control are outside that enumeration; the compiled copy loop is checked by disassembly. The masking depends on code generation, so a new compiler, flag set or target requires the disassembly check and the sweep to be repeated.

\section{Faults during and before signing on the checked designs}\label{sec:o1}
The post-sign sweeps of Section~\ref{sec:hardened} start from fixed faulty candidates, so they do not show what the checked designs do under the populations during and before signing. We therefore ran F1, pre-call, F2a and F2c-prime on W5 checked and W5 hardened in the two RV32IMC images of the W5 hardened sweep (SHA-256 prefixes \texttt{b6754c1c} for \texttt{-O2} and \texttt{d16f4210} for \texttt{-Os}), with W1 and W5 from the same images as matched controls. The campaign workers are the unmodified scripts of the sealed campaigns; only image-specific facts were supplied (core and boundary addresses, the \textsc{ExpandMask} return, the mask base, the $\rho''$ hash call and the staged-candidate offset), each checked on 32 clean calls: the mask at the recorded base equals a host recomputation of \textsc{ExpandMask}, and the seed buffer is zero before the $\rho''$ call and equals $H(K\parallel rnd\parallel\mu)$ after it. Before any new trial, the workers reproduced 218 sealed trials (F1, pre-call, F2a, F2c-prime) on this host in every compared field (category, status, $L$, final-$B$ hash, fault step, write counts, recovered coefficients). Seed rules are unchanged, so the controls draw the same faults as the sealed campaigns; their pre-call, F2a and F2c-prime counts equal those of Tables~\ref{tab:space-summary}, \ref{tab:w6d-f2} and~\ref{tab:w6d-f2c}, while their F1 counts differ from Table~\ref{tab:w6d-f1} because F1 draws its fault step from the instructions of the image.

\begin{table*}[tb]\centering\footnotesize\setlength{\tabcolsep}{4.5pt}
\caption{Populations during and before signing on the W5 hardened images (RV32IMC, both builds and both signing modes pooled), with W1 and W5 from the same images as controls. Classes as in Table~\ref{tab:w6d-f1}, with P a rejected call whose complete candidate was in $B$, D any other rejected call and T every halt, whatever $B$ held. All pre-call M outputs are flips of the key seed $K$, mask-consistent under the faulted key; our solvers recovered no coefficients from them.}\label{tab:o1}
\begin{tabular}{llrrrrrrrr}\toprule
Population & Design & $N$ & I & C & M & D & P & S & T \\ \midrule
F1 single bit & W1 & 1,400 & 745 & 46 & 19 & 0 & 305 & 0 & 285 \\
 & W5 & 1,400 & 755 & 43 & 19 & 273 & 0 & 0 & 310 \\
 & W5 checked & 1,400 & 775 & 49 & 0 & 300 & 0 & 1 & 275 \\
 & W5 hardened & 1,400 & 748 & 45 & 0 & 298 & 0 & 0 & 309 \\
Pre-call key & W1 & 1,400 & 1,011 & 0 & 15 & 0 & 374 & 0 & 0 \\
 & W5 & 1,400 & 1,017 & 0 & 24 & 359 & 0 & 0 & 0 \\
 & W5 checked & 1,400 & 1,051 & 0 & 18 & 331 & 0 & 0 & 0 \\
 & W5 hardened & 1,400 & 1,022 & 1 & 16 & 359 & 0 & 0 & 2 \\
\bottomrule\end{tabular}\end{table*}

\begin{table}[tb]\centering\footnotesize\setlength{\tabcolsep}{3pt}
\caption{Mask and seed faults on the W5 hardened images ($N=400$ per cell). Leaky: released mask-inconsistent signature giving 768 coefficients. Other valid: released mask-consistent signature. Detected: status $-1$, $L=99$, $B$ untouched.}\label{tab:o1mask}
\begin{tabular}{lrrrrr}\toprule
 & \multicolumn{3}{c}{F2a row flips} & \multicolumn{2}{c}{F2c-prime seed-hash skip} \\ \cmidrule(lr){2-4}\cmidrule(lr){5-6}
Design & Leaky & Other valid & Detected & Full $s_1$ & Detected \\ \midrule
W1 & 98 & 302 & 0 & 400 & 0 \\
W5 & 109 & 291 & 0 & 400 & 0 \\
W5 checked & 0 & 303 & 97 & 0 & 400 \\
W5 hardened & 0 & 300 & 100 & 0 & 400 \\
\bottomrule\end{tabular}\end{table}

W5 checked and W5 hardened released no mask-inconsistent output under F1 (0/1,400 each; 95\% Wilson upper bound 0.27\%) or F2a (0/400; 0.95\%), and nothing under F2c-prime (400/400 detected each), whereas W1 and W5 in the same images released 19 mask-inconsistent F1 outputs each, 98 and 109 leaky F2a outputs, and the complete $s_1$ in all 800 F2c-prime trials (Tables~\ref{tab:o1} and~\ref{tab:o1mask}). The 18 W5 checked and 16 W5 hardened pre-call M outputs all followed flips of $K$ and are mask-consistent under the faulted key; our solvers recovered no coefficients from them. Fault draws are seeded by the design name, so each design sees different flips: the one pre-call C output of W5 hardened followed a flip in $s_2$ and is a valid, mask-consistent signature, and its two pre-call halts followed flips in the stored $\mathit{tr}$ and wrote neither $B$ nor $L$. No rejected or halted call of W5, W5 checked or W5 hardened wrote $B$ at all, so these designs had no partial exposure either; W1 signs into $B$, so all its rejected calls held the complete candidate (P), and 170 of its 285 halted F1 calls had written to $B$ before halting, one of them the complete candidate (counted under T). Mask-consistent alternatives (C) were released at about the same rate by all four designs (43--49 per 1,400 F1 calls), since the mask check does not target them. One F1 stack upset in W5 checked (\texttt{-Os}, hedged trial 151) flipped bit~11 of the saved pointer to $B$ (\texttt{0x80000} to \texttt{0x80800}): the verified signature was copied 2,048 bytes too far, so the call returned~0 with $L=2420$ while $B$ held zeros and 372 shifted signature bytes, and 2,048 bytes beyond $B$ were overwritten. The 372 bytes in $B$ are the first bytes of the verified signature, each 2,048 positions from its place, so the trial meets neither exposure criterion; it is the S outcome of Table~\ref{tab:o1} (local accept, reference reject), and no design protects the destination pointer. The four campaigns (14,400 trials including the controls) took 38 minutes on two host cores.

\section{Limits, design recommendation, and conclusion}\label{sec:limits}
Private staging with a dual-channel mask check costs less than half the guest-instruction overhead of W6d or W6e in the tested images, at roughly 2.4~KB more static wrapper stack than W6e, but, given a faulty candidate from an earlier signing fault, its single release comparison is a single point of failure for one additional fault (Section~\ref{sec:hardened}). With a hardened release decision, the same wrapper showed no candidate release, no matching written run containing 16 or more non-zero candidate bytes and no success status in its declared exhaustive populations of one additional fault, at \WPHardDeltaMin{}--\WPHardDeltaMax{} percentage points of additional cost. We observed \WPHardNoCandidate{} trials with non-candidate buffer writes, \WPHardLength{} corrupted lengths and \WPHardHalted{} halts. We recommend redundancy and doubly masked publication for the release decision of private staging on the four tested binaries. W5 hardened was evaluated under the F1, pre-call, F2a and F2c-prime populations (Section~\ref{sec:o1}), but not under the adjacent-bit or persistent-data populations. Streaming masked publication is relevant to tightly constrained signers, including implementations below 12~KB of stack~\cite{GKS21}, only with stronger fault protection of SHAKE and every packing store. Evaluations of embedded signers should therefore examine what the output buffer exposes before the release decision completes, not only the returned status and the reported length.

The sealed W6d and W6e binaries fail the confidentiality objective. On all four W6d images a peripheral could decode the candidate before an error return with unchanged $L$; both \texttt{-Os} images had a second route. The authors verified five W6e disclosures from raw write logs; two RV \texttt{-O2} calls returned corrupted reported lengths exceeding the buffer size. Recovering 768 coefficients required an earlier mask fault and a clean same-coins reference. The exhaustive post-sign counts cover only the declared sites. Packing and Keccak sweeps stopped after the counterexamples, leaving the packing-site distribution unknown. A revised design requires a new binary evaluation.

F1, adjacent-bit, persistent and pre-call Wilson intervals apply to their seeded random strata only. Their workload schedule and targets do not yield hardware vulnerability factors. The \SpaceChangedSeed{} W6d pre-call stored-$K$ alternatives, like the 18 and 16 of W5 checked and W5 hardened (Section~\ref{sec:o1}), are mask-consistent under the faulted key and yielded no recovered coefficients. The same-coins differential solver does not apply to fresh hedged signatures without a clean same-coins reference. The scoped PC and address trace equality covers five named secret-touching functions on three inputs per build, not the whole call. Power and electromagnetic leakage of unmasked $y$ remains unmeasured~\cite{HNP25}.

\paragraph{Implications for spaceborne signers.}
On a spacecraft, a radio or telemetry DMA channel may read directly from the signature buffer. In our persistent-data runs, single-bit upsets in $B$ separated the three contracts clearly: W1 had \SpaceBufSDCWOne{}/\SpaceBufN{} silent corruptions (locally accepted outputs rejected by the reference), W6d had \SpaceBufSDCWSixD{}/\SpaceBufN{} and W5 had \SpaceBufSDCWFive{}/\SpaceBufN{}. Because W1 verifies in place and W6d unmasks in place, bytes the verifier has already checked remain in $B$ while the call keeps running, whereas W5 writes $B$ only during the final copy. The counts are conditional on one upset at a uniformly drawn step of the call. The emulation stops at return, so exposure while a peripheral waits to read the buffer is not measured, and the counts are not mission rates, which would require the orbit's radiation environment, the device's upset response and the exposure time~\cite{Heynderickx04,Baumann05}. Designs that publish in place would need to protect or re-check the released bytes until consumption; we did not evaluate such a mechanism.

After S2 rejection in W6d, two 32-byte hint slices remain on each RV stack; Cortex-M3 also retains one incoming-key and one key-confirmation-equal slice in Keccak scratch. These are outside W6d's own frame. For W6e, a 47,000-byte error-path scrub removes the deeper slices in 40 rejected calls, but a literal 32-byte content collision with \texttt{hint[48:80]} remains in 40/40 scans; post-success scans retain 53/53/59/57 matches across the four builds. The inline-assembly register barriers depend on GCC 13.2 register allocation under the tested flags, so new compilers, ABIs or targets need disassembly and fault re-audit. SIFA and safe-error behavior~\cite{DEK+18}, physical voltage or clock glitching on suitable Cortex-M silicon (for example, a 128 KB-SRAM NUCLEO-F207ZG with DWT\_CYCCNT), and power/EM side-channel measurements remain open~\cite{HNP25}. A 20 KB-SRAM NUCLEO-F103RB cannot host the approximately 50 KB portable stack tested here. In the declared exhaustive W5 hardened populations, no injected fault met the candidate-exposure criterion or produced a success status. We observed separate buffer and length integrity failures and halts. These results cover the tested binaries under emulation.

\section*{Use of AI-assisted tools}
The authors wrote the manuscript, designed and conducted the experiments, and interpreted the results. Under the authors’ supervision, AI tools assisted with language editing, code review, and script preparation. Claude Opus 5.5 wrote the Lean 4 proofs, which were checked by the Lean kernel. The authors evaluated the suggestions, decided which changes to incorporate, and take full responsibility for the final manuscript, code, and reported results.

\section*{Supplementary material}
\markboth{Supplementary material}{Supplementary material}
\begingroup
\setcounter{section}{0}
\setcounter{table}{0}
\setcounter{figure}{0}
\renewcommand{\thesection}{S\arabic{section}}
\renewcommand{\thetable}{S\arabic{table}}
\renewcommand{\thefigure}{S\arabic{figure}}
\renewcommand{\theHsection}{supp.\arabic{section}}
\renewcommand{\theHtable}{supp.\arabic{table}}
\renewcommand{\theHfigure}{supp.\arabic{figure}}
\renewcommand{\slabelprefix}{supp:}
\section{Historical reliability evidence}\label{\slabelprefix sec:history}
The older reliability data in Table~\ref{\slabelprefix tab:outcomes} is what led us to check internal signer relations instead of relying on public verification alone. We ran deterministic signing on a pilot cohort (repeated runs of one workload) and a diversity cohort (synthetic keys crossed with messages), injecting faults into the cached public matrix, packed signing key, signature buffer and emulated registers. Here we read those archived summary counts without re-running the old campaign, and neither its per-trial logs nor those of the W4b compiler study in Section~\ref{\slabelprefix sec:w4b} are bundled in the artifact.

\begin{table}[!htbp]
\centering\footnotesize\setlength{\tabcolsep}{3pt}
\caption{Archived signing outcomes over 6,400 scheduled trials. Identical signatures and valid alternatives (Alt.) sum to the reference-valid count.}\label{\slabelprefix tab:outcomes}
\begin{tabularx}{\linewidth}{>{\raggedright\arraybackslash}X>{\raggedright\arraybackslash}Xrrrrrrr}
\toprule
Cohort & Domain & n & Ref. valid & Identical & Alt. & Halted & Detected & SDC \\
\midrule
Pilot & Cached matrix & 1,000 & 0 & 0 & 0 & 0 & 1,000 & 0 \\
Pilot & Packed key & 1,000 & 755 & 742 & 13 & 0 & 245 & 0 \\
Pilot & Signature & 1,000 & 0 & 0 & 0 & 0 & 1,000 & 0 \\
Pilot & RV32 registers & 200 & 159 & 140 & 19 & 39 & 2 & 0 \\
Diversity & Cached matrix & 1,000 & 0 & 0 & 0 & 0 & 1,000 & 0 \\
Diversity & Packed key & 1,000 & 763 & 750 & 13 & 0 & 237 & 0 \\
Diversity & Signature & 1,000 & 0 & 0 & 0 & 0 & 1,000 & 0 \\
Diversity & RV32 registers & 200 & 145 & 125 & 20 & 42 & 13 & 0 \\
\bottomrule
\end{tabularx}
\end{table}

In Table~\ref{\slabelprefix tab:outcomes}, a detected trial is one rejected by local VAS, while a reference-valid output is either byte-identical to the clean signature or a changed signature that is independently valid for the same inputs, and SDC means local acceptance with reference rejection. Halted runs produce no signature (\Completed{} of \Trials{} scheduled trials completed), so folding halts into rejections would answer a different question.

Out of the completed trials, \Related{} outputs met the archived four-row relation with a changed challenge and a known synthetic signing reference, and local VAS rejected every one of them. One other archived output was a changed, reference-valid signature that matched only three of the four row relations, and both the clean and changed signatures passed an independent OpenSSL check. That single example shows that public validity does not guarantee agreement with the reference on every internal relation. Unlike that archived paired diagnostic (which knew a clean reference), the live wrapper check uses the coins and accepting counter of the current call; we did not replay those historical trials against either staged or masked release.

\section{Descriptor-based wrapper W4b}\label{\slabelprefix sec:w4b}
W4b uses a descriptor with a compiler barrier and volatile reads so that verification metadata stays intact across the signing call, though it still writes the signature directly into $B$. In the compiler study we observed \Reads{} post-barrier volatile reads across \Configurations{} configurations, and Table~\ref{\slabelprefix tab:descriptor} lists the paired hedged guest instruction counts (this study does not classify register sharing or stack-slot isolation).

\begin{table}[htbp]
\centering\small
\caption{W4b on the two historical hedged message fixtures per build. Delta is the instruction difference from W1.}\label{\slabelprefix tab:descriptor}
\begin{tabular}{lrrr}
\toprule
Build & Message bytes & Total instructions & Delta \\
\midrule
\texttt{-O2} & 64 & 11,129,317 & 0 \\
\texttt{-O2} & 35 & 9,699,125 & 0 \\
\texttt{-Os} & 64 & 7,428,386 & 187 \\
\texttt{-Os} & 35 & 6,457,209 & 187 \\
\bottomrule
\end{tabular}
\end{table}

\section{Clean-evaluation detail}\label{\slabelprefix sec:clean-detail}
\paragraph{Images.}
The older W1, W5 and W6 numbers come from audited common RV32IMC images, while final W6d runs on fresh common RV32IMC and Cortex-M3 Thumb-2 images compiled with GCC~13.2 at \texttt{-O2} and \texttt{-Os}~\cite{mldsanative,QuynhV15}. Standalone section-GC links and common images measure two different footprints.

\paragraph{Time.}
Section~\ref{\slabelprefix app:historical} holds the historical clean tables cited here, copied verbatim from the archived release rather than rebuilt from primary records in the artifact (the 13 frozen displays are listed in \texttt{eval/legacy\_tex\_assets.json}). Table~\ref{\slabelprefix tab:w6-counts} gives the distribution across paired runs, Table~\ref{\slabelprefix tab:w6-overhead} lists suite means and Table~\ref{\slabelprefix tab:w6-fixtures} shows exact reproduction of the old W1 and W5 counts on the original fixtures. Because rejection counts vary across messages, single-message percentage overhead depends on the workload; the consistency check runs only once after signing accepts, yet total overhead still includes message hashing and signing-work variation, so these numbers do not prove independence from rejection counts.
\begin{table*}[tb]
\centering\small\setlength{\tabcolsep}{4pt}
\caption{Historical mean RV32IMC guest instructions by phase for W1 and W6 across 44 paired calls per build. The profiler reconciles each call before rounding the means.}\label{\slabelprefix tab:w6-phases}
\begin{tabular}{lrrrr}
\toprule
Build & Phase & W1 & W6 & Paired delta \\
\midrule
\texttt{-O2} & Signing core & 8,909,674.2 & 8,892,915.4 & -16,758.8 \\
\texttt{-O2} & Masked packing & 0.0 & 516,415.0 & 516,415.0 \\
\texttt{-O2} & Verification and bounds & 3,559,607.9 & 3,962,495.9 & 402,888.0 \\
\texttt{-O2} & Mask consistency & 0.0 & 1,147,717.0 & 1,147,717.0 \\
\texttt{-O2} & Release and hygiene & 38.0 & 524,351.5 & 524,313.5 \\
\texttt{-O2} & Total & 12,469,320.1 & 15,043,894.8 & 2,574,574.7 \\
\texttt{-Os} & Signing core & 6,021,847.0 & 6,043,180.5 & 21,333.5 \\
\texttt{-Os} & Masked packing & 0.0 & 321,549.0 & 321,549.0 \\
\texttt{-Os} & Verification and bounds & 2,322,047.8 & 2,513,334.8 & 191,287.0 \\
\texttt{-Os} & Mask consistency & 0.0 & 689,882.5 & 689,882.5 \\
\texttt{-Os} & Release and hygiene & 37.0 & 335,887.0 & 335,850.0 \\
\texttt{-Os} & Total & 8,343,931.8 & 9,903,833.8 & 1,559,902.0 \\
\bottomrule
\end{tabular}
\end{table*}

\paragraph{Attribution.}
Our profiler charges each guest instruction to the innermost active phase helper: signing covers rejections and hint building, public verification covers shared decoding and loop bookkeeping and release/hygiene covers explicit wipes, entropy handling and dispatch. Since the W1 baseline packs inside the signer itself, per-phase deltas depend on where those boundaries sit even when whole-call totals match exactly. Per-call phase sums reproduce the independent totals and paired deltas, and mask consistency is the largest mean added phase cost at both \texttt{-O2} and \texttt{-Os} (Table~\ref{\slabelprefix tab:w6-phases}).

\FloatBarrier
\paragraph{Storage.}
Figure~\ref{\slabelprefix fig:frame} plots the static wrapper frames (including W6d) and Table~\ref{\slabelprefix tab:w6-memory} keeps the older W6 guest-peak numbers. Tables~\ref{\slabelprefix tab:w6d-clean} and~\ref{\slabelprefix tab:w6d-arm-clean} repeat the final W6d clean-cost tables from the main paper (Table~\ref{\slabelprefix tab:w6-m3} is the old static Thumb link only, while Table~\ref{\slabelprefix tab:w6d-arm-clean} adds emulated Cortex-M3 runs), and Table~\ref{\slabelprefix tab:w6e-clean} gives the directly measured W6e and W5 checked clean costs.

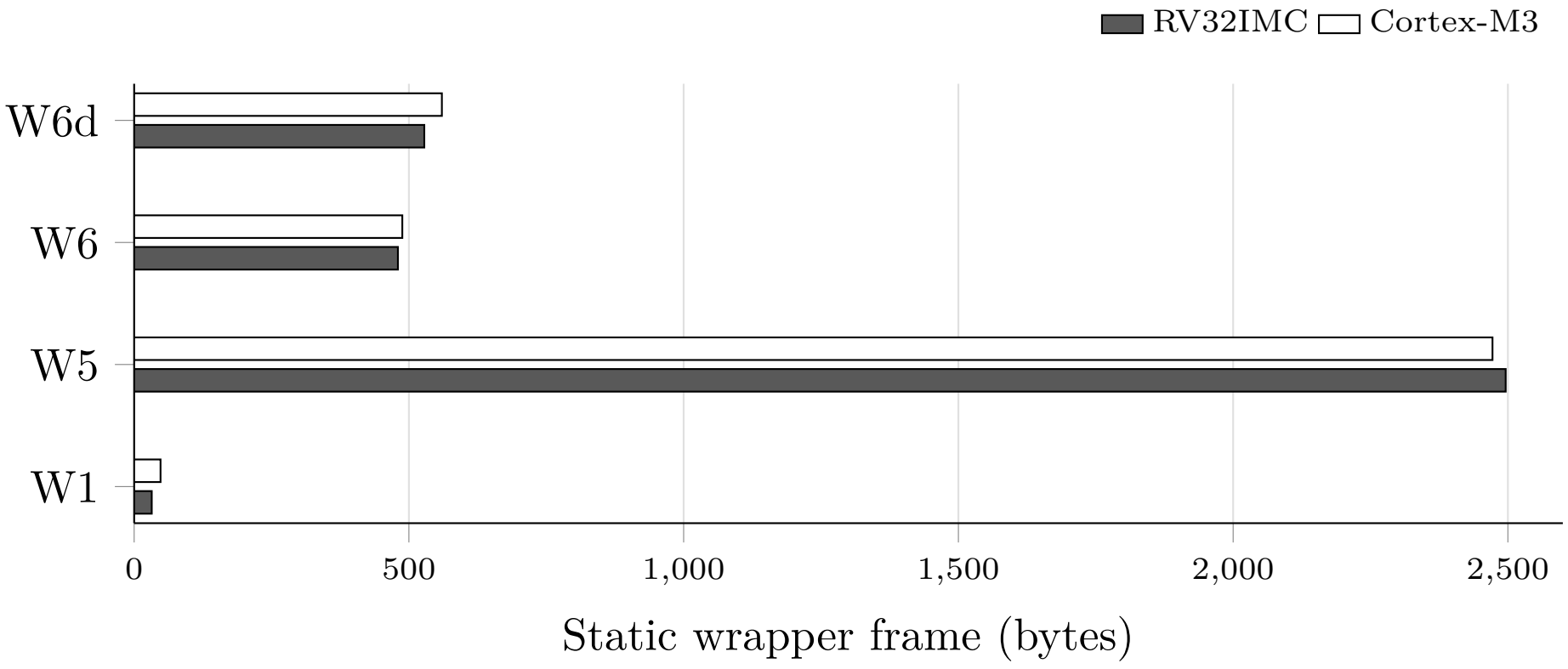
\begin{figure}[htbp]
\centering
\begin{tikzpicture}
\begin{axis}[xbar,width=.93\linewidth,height=5cm,bar width=5pt,xmin=0,xmax=2600,xtick={0,500,1000,1500,2000,2500},scaled x ticks=false,
xticklabel style={font=\scriptsize},
xlabel={Static wrapper frame (bytes)},ytick={1,2,3,4},yticklabels={W1,W5,W6,W6d},
legend style={at={(1,1.06)},anchor=south east,legend columns=2,draw=none,font=\scriptsize},
legend image code/.code={\draw[#1] (0pt,-2pt) rectangle (9pt,2pt);},
major x grid style={black!12},xmajorgrids,tick align=outside,axis lines*=left]
\addplot[fill=black!65,draw=black] coordinates {(32,1) (2496,2) (480,3) (528,4)};
\addplot[fill=white,draw=black] coordinates {(48,1) (2472,2) (488,3) (560,4)};
\legend{RV32IMC,Cortex-M3}
\end{axis}
\end{tikzpicture}
\caption{Wrapper frame sizes at \texttt{-O2}. W6 values are historical; W6d values come from Tables~\ref{\slabelprefix tab:w6d-clean} and~\ref{\slabelprefix tab:w6d-arm-clean}. The stack used by callees is accounted for separately in the guest high-water measurement.}\label{\slabelprefix fig:frame}
\end{figure}
\begin{table*}[tb]\centering\scriptsize\setlength{\tabcolsep}{3pt}
\caption{Paired RV32IMC clean cost. Instruction means are over 44 calls per build; percentages are relative to W1. Text is the linked common-image size for each W6-family variant, not an isolated wrapper size; W1 and W5 are linked into every common image. W6c dual is the dual-recompute variant without the later \texttt{publish\_length} guard. Display values are rounded from the exact JSON.}\label{\slabelprefix tab:w6d-clean}
\begin{tabular}{llrrrrr}\toprule
Build & Wrapper & Mean instructions & Overhead (\%) & Static frame (B) & Peak stack (B) & Common .text (B) \\ \midrule
\texttt{-O2} & W1 & 12,469,320.1 & 0.00 & 32 & 49,768 & --- \\
\texttt{-O2} & W5 & 12,481,481.1 & 0.10 & 2,496 & 52,232 & --- \\
\texttt{-O2} & W6 & 15,043,894.8 & 20.65 & 480 & 50,008 & 30,274 \\
\texttt{-O2} & W6b & 15,043,926.8 & 20.65 & 480 & 50,008 & 30,292 \\
\texttt{-O2} & W6c dual & 16,099,862.8 & 29.12 & 528 & 50,056 & 30,898 \\
\texttt{-O2} & W6d & 15,176,602.3 & 21.71 & 528 & 50,056 & 31,070 \\
\texttt{-Os} & W1 & 8,343,931.8 & 0.00 & 32 & 49,524 & --- \\
\texttt{-Os} & W5 & 8,360,931.8 & 0.20 & 2,496 & 51,988 & --- \\
\texttt{-Os} & W6 & 9,903,833.8 & 18.70 & 480 & 49,764 & 20,012 \\
\texttt{-Os} & W6b & 9,903,861.8 & 18.70 & 480 & 49,764 & 20,032 \\
\texttt{-Os} & W6c dual & 10,567,624.8 & 26.65 & 512 & 49,796 & 20,616 \\
\texttt{-Os} & W6d & 10,056,071.8 & 20.52 & 528 & 49,812 & 20,708 \\
\bottomrule\end{tabular}\end{table*}

\begin{table}[tb]\centering\scriptsize\setlength{\tabcolsep}{3pt}
\caption{Emulated Cortex-M3 clean cost over 44 paired calls per build, in guest instructions rather than cycles. Text is the common linked image.}\label{\slabelprefix tab:w6d-arm-clean}
\begin{tabular}{llrrrrr}\toprule
Build & Wrapper & Mean instr. & vs W1 (\%) & Frame (B) & Peak (B) & .text (B) \\ \midrule
\texttt{-O2} & W1 & 8,045,075.9 & 0.00 & 48 & 49,660 & 23,540 \\
\texttt{-O2} & W5 & 8,054,781.9 & 0.12 & 2,472 & 52,084 & 23,540 \\
\texttt{-O2} & W6d & 9,829,263.0 & 22.18 & 560 & 49,932 & 23,540 \\
\texttt{-Os} & W1 & 7,773,833.9 & 0.00 & 48 & 49,528 & 16,644 \\
\texttt{-Os} & W5 & 7,785,962.9 & 0.16 & 2,472 & 51,952 & 16,644 \\
\texttt{-Os} & W6d & 9,362,574.0 & 20.44 & 552 & 49,808 & 16,644 \\
\bottomrule\end{tabular}\end{table}

\begin{table*}[tb]\centering\scriptsize\setlength{\tabcolsep}{4pt}
\caption{Directly measured Checkpoint A clean cost over 44 paired calls per image. Overhead is guest instructions relative to W1 in the same common ELF. The text column is the standalone wrapper link, not the common ELF.}\label{\slabelprefix tab:w6e-clean}
\begin{tabular}{lllrrrrr}\toprule
ISA & Build & Wrapper & Mean instructions & Overhead (\%) & Frame (B) & Peak (B) & Text (B) \\ \midrule
RV32IMC & \texttt{-O2} & W5 checked & 13,657,241.6 & 9.53 & 2,960 & 52,424 & 19,448 \\
RV32IMC & \texttt{-O2} & W6e & 15,283,649.1 & 22.57 & 528 & 49,992 & 20,216 \\
RV32IMC & \texttt{-Os} & W5 checked & 9,146,521.9 & 9.62 & 2,960 & 52,228 & 14,176 \\
RV32IMC & \texttt{-Os} & W6e & 10,180,867.9 & 22.02 & 528 & 49,796 & 14,860 \\
Cortex-M3 & \texttt{-O2} & W5 checked & 8,854,167.0 & 10.06 & 2,952 & 52,300 & 14,044 \\
Cortex-M3 & \texttt{-O2} & W6e & 9,925,976.0 & 23.38 & 560 & 49,908 & 15,052 \\
Cortex-M3 & \texttt{-Os} & W5 checked & 8,526,922.2 & 9.69 & 2,952 & 52,208 & 11,292 \\
Cortex-M3 & \texttt{-Os} & W6e & 9,489,782.2 & 22.07 & 552 & 49,808 & 12,118 \\
\bottomrule\end{tabular}\end{table*}

\begin{table*}[tb]\centering\scriptsize\setlength{\tabcolsep}{4pt}
\caption{Instruction savings of final W6d relative to the guarded dual-recompute variant. Signed phase differences retain the measured direction; rows sum to the paired whole-call difference. This paired comparison includes the \texttt{publish\_length} guard added to W6c dual, explaining the approximately 60-instruction difference from subtracting the unguarded W6c dual mean in Table~\ref{\slabelprefix tab:w6d-clean}.}\label{\slabelprefix tab:w6d-phase-savings}
\begin{tabular}{lrrrrrr}\toprule
Build & Sign & Masked pack & Verify/bounds & Mask consistency & Release/hygiene & Total \\ \midrule
\texttt{-O2} & 0 & 0 & 144 & 930,684 & -7,507 & 923,321 \\
\texttt{-Os} & 0 & 0 & 141 & 521,480 & -10,003 & 511,618 \\
\bottomrule\end{tabular}\end{table*}

\paragraph{Cost trade-off.}
Without the later publication guard, W6c dual (Table~\ref{\slabelprefix tab:w6d-clean}) adds 29.12\% on RV32 at \texttt{-O2}, against \WDSpeedOver{} for W6d. Table~\ref{\slabelprefix tab:w6d-phase-savings} lists the five-phase paired differences against the guarded dual build: at \texttt{-O2}, mask consistency saves 930,684 instructions and verification saves 144 while release and hygiene add 7,507, for a net saving of 923,321 instructions; W6d shares mask expansion and NTT and repeats only the cheap subtraction and comparison passes. The post-sign sweeps of the paper cover only part of the call, and its masked-packing counterexamples set a separate, decisive boundary.

\paragraph{Visibility.}
Across all \GuestCalls{} successful W6 runs, our write hook on $B$ and $L$ recorded one sequential pass of masked writes followed by the unmasking pass, with $L$ written only after the last output byte. Those traces are historical W6 data; for W6d, the structural audit below checks that $B$ sees only XOR writes and that the sole write to $L$ happens after release, and the F2 tables of the main paper give the concealed-buffer entropy of W6d. Table~\ref{\slabelprefix tab:w6-observer} lists empirical Shannon entropy and accidental byte matches against the final signature (with finite-sample bias on per-call estimates); byte histograms can catch gross disclosure or ordering bugs but cannot establish computational indistinguishability, which rests on fresh secret entropy and SHAKE256.
\begin{table*}[tb]
\centering\small\setlength{\tabcolsep}{3pt}
\caption{Historical pre-release observations across 88 W6 traces, with 44 traces per build. Entropy is measured in bits per byte. An independent uniform byte matches the final signature byte with probability $1/256$ (0.39\%).}\label{\slabelprefix tab:w6-observer}
\begin{tabular}{lrrrrrr}
\toprule
Build & Bytes & Entropy (bits) & Per-call min & Per-call max & Matches & Match (\%) \\
\midrule
\texttt{-O2} & 106,480 & 7.99822 & 7.9082 & 7.9353 & 440 & 0.4132 \\
\texttt{-Os} & 106,480 & 7.99836 & 7.9081 & 7.9416 & 421 & 0.3954 \\
\bottomrule
\end{tabular}
\end{table*}

\FloatBarrier
\paragraph{Compiled structure.}
On the linked RV32 binaries we run a scoped CFG check that tracks caller-pointer origins, stack-relative spills and modeled calling conventions. For final W6d it verifies \texttt{inspect} $\to$ \texttt{release} $\to$ \texttt{publish\_length} dominance, verifier-challenge binding into the KDF, XOR-only writes to $B$, the dual guard on the single $L$ store, fail-closed row checks and the volatile wipe loop. Table~\ref{\slabelprefix tab:structure} separates these RV32 CFG results from the historical W6 audit and from Cortex-M3, where we check compiled instruction and call patterns instead of whole-program CFG dominance; neither static check replaces the fault sweeps.
\begin{table*}[tb]\centering\scriptsize\setlength{\tabcolsep}{4pt}
\caption{Structural audit. W6 rows are the historical RV32 CFG audit; their wipe number counts retained object call relocations. Final W6d wipe counts are exact static \texttt{inspect}/\texttt{release} call sites. RV32 checks model CFG dominance and pointer routes; the Cortex-M3 audit checks compiled instruction/call patterns, not whole-program CFG dominance. Dual checks both publication guards.}\label{\slabelprefix tab:structure}
\begin{tabular}{lllcccccc}\toprule
ISA & Build & Entry & Audit & Verifier KDF & XOR $B$ & $L$ guard & Row checks & Wipe sites \\ \midrule
RV32 & \texttt{-O2} & W6 & CFG & Pass & Pass & Ordered & --- & 15 relocs \\
RV32 & \texttt{-O2} & W6d & CFG & Pass & Pass & Dual & 2 words/4 bounds & 14/6 \\
M3 & \texttt{-O2} & W6d & Pattern & Pass & Pass & Dual & 2 passes/bounds & 14/6 \\
RV32 & \texttt{-Os} & W6 & CFG & Pass & Pass & Ordered & --- & 15 relocs \\
RV32 & \texttt{-Os} & W6d & CFG & Pass & Pass & Dual & 2 words/4 bounds & 14/6 \\
M3 & \texttt{-Os} & W6d & Pattern & Pass & Pass & Dual & 2 passes/bounds & 14/6 \\
\bottomrule\end{tabular}\end{table*}

\clearpage
% Allow the frozen displays to appear here, below their section heading.
\begingroup
\expandafter\let\expandafter\historicaltable\csname table*\endcsname
\expandafter\def\csname table*\endcsname[#1]{\historicaltable[!htbp]}
\section{Historical clean tables}\label{\slabelprefix app:historical}
Tables~\ref{\slabelprefix tab:w6-counts}--\ref{\slabelprefix tab:w6-m3} hold the verified historical clean measurements cited in Section~\ref{\slabelprefix sec:clean-detail}.
\begin{table*}[tb]
\centering\small\setlength{\tabcolsep}{4pt}
\caption{Historical RV32IMC guest instructions for 22 workloads per mode and build. Combined rows summarize 44 calls per wrapper and build.}\label{\slabelprefix tab:w6-counts}
\begin{tabular}{lrrrrrr}
\toprule
Build & Mode & Entry & Mean & Median & Min & Max \\
\midrule
\texttt{-O2} & both & W1 & 12,469,320.1 & 11,409,463.5 & 8,333,467 & 31,338,777 \\
\texttt{-O2} & both & W5 & 12,481,481.1 & 11,421,624.5 & 8,345,628 & 31,350,938 \\
\texttt{-O2} & both & W6 & 15,043,894.8 & 14,044,395.0 & 10,829,001 & 33,811,798 \\
\texttt{-O2} & deterministic & W1 & 13,213,869.6 & 11,921,981.0 & 8,333,467 & 31,338,777 \\
\texttt{-O2} & deterministic & W5 & 13,226,030.6 & 11,934,142.0 & 8,345,628 & 31,350,938 \\
\texttt{-O2} & deterministic & W6 & 15,787,295.5 & 14,485,695.0 & 10,829,001 & 33,811,798 \\
\texttt{-O2} & hedged & W1 & 11,724,770.7 & 11,205,690.5 & 8,333,649 & 21,308,706 \\
\texttt{-O2} & hedged & W5 & 11,736,931.7 & 11,217,851.5 & 8,345,810 & 21,320,867 \\
\texttt{-O2} & hedged & W6 & 14,300,494.1 & 13,738,744.0 & 10,829,263 & 23,961,623 \\
\texttt{-Os} & both & W1 & 8,343,931.8 & 7,590,091.0 & 5,531,032 & 21,247,876 \\
\texttt{-Os} & both & W5 & 8,360,931.8 & 7,607,091.0 & 5,548,032 & 21,264,876 \\
\texttt{-Os} & both & W6 & 9,903,833.8 & 9,176,028.0 & 7,035,920 & 22,769,867 \\
\texttt{-Os} & deterministic & W1 & 8,854,144.3 & 7,988,997.5 & 5,531,032 & 21,247,876 \\
\texttt{-Os} & deterministic & W5 & 8,871,144.3 & 8,005,997.5 & 5,548,032 & 21,264,876 \\
\texttt{-Os} & deterministic & W6 & 10,415,338.0 & 9,565,818.5 & 7,035,920 & 22,769,867 \\
\texttt{-Os} & hedged & W1 & 7,833,719.4 & 7,472,310.0 & 5,531,259 & 14,398,104 \\
\texttt{-Os} & hedged & W5 & 7,850,719.4 & 7,489,310.0 & 5,548,259 & 14,415,104 \\
\texttt{-Os} & hedged & W6 & 9,392,329.5 & 8,999,370.5 & 7,036,227 & 16,032,681 \\
\bottomrule
\end{tabular}
\end{table*}

\begin{table*}[tb]
\centering\small\setlength{\tabcolsep}{4pt}
\caption{Historical mean additional RV32IMC guest instructions for W6 on the same 22 workloads in each mode. Percentages compare paired suite means.}\label{\slabelprefix tab:w6-overhead}
\begin{tabular}{lrrrrr}
\toprule
Build & Mode & vs W1 & vs W1 (\%) & vs W5 & vs W5 (\%) \\
\midrule
\texttt{-O2} & both & 2,574,574.7 & 20.65 & 2,562,413.7 & 20.53 \\
\texttt{-O2} & deterministic & 2,573,425.9 & 19.48 & 2,561,264.9 & 19.37 \\
\texttt{-O2} & hedged & 2,575,723.4 & 21.97 & 2,563,562.4 & 21.84 \\
\texttt{-Os} & both & 1,559,902.0 & 18.70 & 1,542,902.0 & 18.45 \\
\texttt{-Os} & deterministic & 1,561,193.8 & 17.63 & 1,544,193.8 & 17.41 \\
\texttt{-Os} & hedged & 1,558,610.2 & 19.90 & 1,541,610.2 & 19.64 \\
\bottomrule
\end{tabular}
\end{table*}

\begin{table*}[tb]
\centering\small\setlength{\tabcolsep}{4pt}
\caption{Historical RV32IMC guest instructions for the two original message fixtures in both signing modes and builds.}\label{\slabelprefix tab:w6-fixtures}
\begin{tabular}{lrrrrr}
\toprule
Build & Bytes & Mode & W1 & W5 & W6 \\
\midrule
\texttt{-O2} & 35 & deterministic & 31,338,777 & 31,350,938 & 33,811,798 \\
\texttt{-O2} & 35 & hedged & 9,699,125 & 9,711,286 & 12,194,355 \\
\texttt{-O2} & 64 & deterministic & 19,127,847 & 19,140,008 & 21,608,280 \\
\texttt{-O2} & 64 & hedged & 11,129,317 & 11,141,478 & 13,624,186 \\
\texttt{-Os} & 35 & deterministic & 21,247,876 & 21,264,876 & 22,769,867 \\
\texttt{-Os} & 35 & hedged & 6,457,022 & 6,474,022 & 7,961,827 \\
\texttt{-Os} & 64 & deterministic & 12,917,360 & 12,934,360 & 14,439,621 \\
\texttt{-Os} & 64 & hedged & 7,428,199 & 7,445,199 & 8,933,215 \\
\bottomrule
\end{tabular}
\end{table*}

\begin{table*}[tb]
\centering\small\setlength{\tabcolsep}{4pt}
\caption{Historical RV32 memory in bytes for W1, W5 and W6. Frame is the static wrapper allocation; peak is the deepest changed stack byte over 44 calls per wrapper and build.}\label{\slabelprefix tab:w6-memory}
\begin{tabular}{lrrrrrrr}
\toprule
Build & Entry & Frame & Peak & Text & Rodata & Common text & Common rodata \\
\midrule
\texttt{-O2} & W1 & 32 & 49,768 & 16,618 & 1,248 & 30,274 & 1,712 \\
\texttt{-O2} & W5 & 2,496 & 52,232 & 16,782 & 1,248 & 30,274 & 1,712 \\
\texttt{-O2} & W6 & 480 & 50,008 & 18,604 & 1,432 & 30,274 & 1,712 \\
\texttt{-Os} & W1 & 32 & 49,524 & 12,228 & 1,488 & 20,012 & 1,704 \\
\texttt{-Os} & W5 & 2,496 & 51,988 & 12,392 & 1,488 & 20,012 & 1,704 \\
\texttt{-Os} & W6 & 480 & 49,764 & 13,408 & 1,432 & 20,012 & 1,704 \\
\bottomrule
\end{tabular}
\end{table*}

\begin{table*}[tb]
\centering\small\setlength{\tabcolsep}{4pt}
\caption{Historical standalone Cortex-M3 links for W1, W5 and W6. Frame, text and read-only data are in bytes for each wrapper and optimization.}\label{\slabelprefix tab:w6-m3}
\begin{tabular}{lrrrr}
\toprule
Build & Entry & Frame & Text & Rodata \\
\midrule
\texttt{-O2} & W1 & 48 & 12,192 & 1,248 \\
\texttt{-O2} & W5 & 2,472 & 12,264 & 1,248 \\
\texttt{-O2} & W6 & 488 & 13,460 & 1,432 \\
\texttt{-Os} & W1 & 48 & 10,142 & 1,440 \\
\texttt{-Os} & W5 & 2,472 & 10,204 & 1,440 \\
\texttt{-Os} & W6 & 488 & 10,986 & 1,432 \\
\bottomrule
\end{tabular}
\end{table*}

\endgroup
\FloatBarrier

\section{Cortex-M3 W5 partial-exposure count}\label{\slabelprefix sec:m3-copy}
On Cortex-M3, the W5 partial-exposure class contains exactly 9,679 sites per build. Disassembly and trial-PC classification show 2,420 byte-load skips, 2,420 byte-store skips, 4,838 branch skip/flip occurrences, and one \texttt{publish\_signature} site. Thus $9{,}679=4\cdot2{,}420-1$ is a numerical coincidence: the \texttt{-O2} byte-copy loop has 9,680 dynamic instructions, while the \texttt{-Os} loop has five instructions per iteration. The per-PC proof is archived as \texttt{w5\_m3\_copy\_disassembly\_proof.json}.

\section{Evidence provenance}\label{\slabelprefix sec:provenance}
Table~\ref{\slabelprefix tab:provenance} identifies the available evidence for the principal claims.
\begin{table}[ht]\centering\small
\caption{Evidence available for the principal claims.}\label{\slabelprefix tab:provenance}
\begin{tabularx}{\linewidth}{@{}p{.32\linewidth}X@{}}\toprule
Claim or display & Evidence and limit \\ \midrule
Sampled upsets and post-sign sweeps & Per-trial records permit recounting outcomes, including W5 checked and hardened releases. \\
Historical reliability and clean displays & Measurements survive as archived summaries and frozen displays; raw per-trial logs from those older runs are no longer available. \\
Five W6e disclosures & Outcome logs and hashes back the reported count, though byte-level re-verification needs the excluded raw write streams. \\
W6e RV -Os results & Measured directly on the archived binary; rebuilding from source produces a different image that is not available for section-by-section diffing. \\
Historical W6 and prepatch W6c attributions & Only archived annotations remain; the original binaries are unavailable for independent instruction-level checks. \\
\bottomrule\end{tabularx}\end{table}

\section{Machine-checked statements}\label{\slabelprefix sec:lean}
The mathematical statements of the paper are formalized in Lean~4 (core library only, no Mathlib; checked with v4.33.0 and v4.33.1), archived on Zenodo as version 3.6.0 at \url{https://doi.org/10.5281/zenodo.24782398}. Every proof is checked by the Lean kernel and uses only the standard axioms \texttt{propext}, \texttt{Classical.choice} and \texttt{Quot.sound}; there is no \texttt{sorry} and no native evaluation. Table~\ref{\slabelprefix tab:lean} lists the statements and their explicit hypotheses. The formalization concerns models: the release decision of \S9 is transcribed by hand from \texttt{src/w5h/w6.c} and starts after the inspection. It does not check any fault-campaign count, cost figure or property of the compiled binaries, and SHAKE256 enters only through the stated no-collision hypotheses.

\begin{table}[ht]\centering\footnotesize
\caption{Statements checked in Lean and their explicit hypotheses.}\label{\slabelprefix tab:lean}
\begin{tabularx}{\linewidth}{@{}p{.07\linewidth}X >{\raggedright\arraybackslash}p{.30\linewidth}@{}}\toprule
Ref. & Statement & Hypotheses \\ \midrule
\S4 & Fixed-length fields make the KDF input injective; an evidence or challenge mismatch changes the outgoing key & no KDF collision on the two inputs \\
\S4 & Bypassing the final comparison publishes $C\oplus S(k_{\rm in})\oplus S(k_{\rm out})$, which equals $C$ iff the two streams agree; after an evidence or challenge mismatch it differs from $C$ & no KDF collision; distinct streams for distinct keys \\
\S7, \S8 & A public incoming key (zero or keyless) lets any reader decode all of $B$; two absorbs at one sponge position cancel & XOR-absorb model \\
\S4, \S9 & OR tokens are zero only on equality; the sum-of-XOR token is zero only on equality iff $255n<2^w$ & inputs of equal length; OR accumulator of at least 8 bits \\
\S9 & W5 checked: one fault on the decision releases the candidate with success status & --- \\
\S9 & W5 hardened, release code of \S9 transcribed by hand: a modelled decision fault forces the early branch either way, replaces one of $t_1$, $t_2$, $m_1$, $m_2$ and $m$ by an arbitrary 32-bit value, or skips one AND of the copy for one byte. Every single decision fault leaves $B$ untouched or all-zero, returns $-1$ and writes $L$ only as 99. The only modelled single fault that publishes the candidate overwrites the shared evidence record with its expected value; a fault in a single load of either record affects only one token, and the expected record is \texttt{static const}. Two token faults publish the candidate. For the transcribed C functions, $\mathrm{ok\_mask}$ is all-ones for a zero token and zero otherwise, and both tokens are zero only on equality & 56-byte evidence records with $E_{\rm obs}\ne E_*$; model starts after the inspection; for the only publishing fault, a candidate with a non-zero byte and an overwrite that keeps 56 bytes \\
\S4 & The three stage constants have weight 32 and each is the XOR of its four step words; the twelve step words have weight 28--36; any two of these 15 values differ in $\ge 21$ bits; a stage word equals its constant iff all four rows pass, and otherwise differs from it in $\ge 26$ bits & --- \\
\S6 & Unaffected rows satisfy $z_j-z'_j=(c-c')s_{1,j}$; one faulted row leaves 768 recoverable coefficients, faults in distinct rows all 1{,}024 & $z=y+cs_1$ for each signature; each mask fault changes only its row; $c-c'$ (or $c$) invertible \\
\S7 & $\kappa\equiv0\pmod 4$ detects a fault iff it changes $\kappa\bmod 4$, so it misses every single-bit or adjacent-bit upset that starts at bit~2 or above & fault-free $\kappa\equiv0\pmod 4$ \\
--- & ML-DSA-44 sizes, the Wilson endpoints for zero counts and the arithmetic identities between reported figures & $z^2\in[3.8414588,3.8414589]$, checked at both ends; $z^2/(n+z^2)$ increases with $z^2$ (not formalized) \\
\bottomrule\end{tabularx}\end{table}

\clearpage
\endgroup
\bibliography{references}
\end{document}